\documentclass[11pt]{amsart}
\usepackage[letterpaper,margin=1.08in]{geometry}
\usepackage{amsmath,amssymb,amsthm}
\usepackage{enumitem}
\usepackage[svgnames]{xcolor}
\usepackage{hyperref}
\hypersetup{colorlinks=true,allcolors=Navy,breaklinks=true,pdftitle={A Complete Classification of Quadratic Exceptional APN Polynomials}}
\newtheorem{theorem}{Theorem}[section]
\newtheorem{proposition}[theorem]{Proposition}
\newtheorem{lemma}[theorem]{Lemma}
\newtheorem{corollary}[theorem]{Corollary}
\title{A Complete Classification of Quadratic Exceptional APN Polynomials}
\author{Xiang Fan}
\address{School of Mathematics, Sun Yat-sen University, Guangzhou 510275, China}
\email{fanx8@mail.sysu.edu.cn}
\hypersetup{pdfauthor={Xiang Fan},pdfkeywords={Exceptional APN polynomials, Gold monomials, additive polynomials, binary linear codes}}

\ifdefined\pdfglyphtounicode
  \pdfglyphtounicode{parenleftbig}{0028}
  \pdfglyphtounicode{parenrightbig}{0029}
  \pdfglyphtounicode{parenleftBig}{0028}
  \pdfglyphtounicode{parenrightBig}{0029}
  \pdfglyphtounicode{parenleftBigg}{0028}
  \pdfglyphtounicode{parenrightBigg}{0029}
  \pdfglyphtounicode{floorleftbigg}{230A}
  \pdfglyphtounicode{floorrightbigg}{230B}
  \pdfglyphtounicode{intersectiondisplay}{2229}
  \pdfglyphtounicode{intersectiontext}{2229}
  \pdfglyphtounicode{productdisplay}{220F}
  \pdfglyphtounicode{producttext}{220F}
  \pdfglyphtounicode{summationdisplay}{2211}
  \pdfglyphtounicode{summationtext}{2211}
  \pdfglyphtounicode{radicalbig}{221A}
\fi
\begin{document}
\begin{abstract}
We classify the formal quadratic polynomials over $k=\mathbb F_{2^m}$ that are almost perfect nonlinear (APN) on infinitely many finite extensions of $k$, a property called exceptionality. Here formal quadratic means that every exponent is zero, a power of two, or a sum of two distinct powers of two. We prove that exceptionality is equivalent to a formal identity $f(Z)=A(B(Z)^{2^s+1})+L(Z)+c$, where $A,B,L$ are additive polynomials over $k$, $c\in k$, $A$ and $B$ permute $k$, and $s\geqslant1$ is coprime to $m$. The representation is unique when $B$ is monic and separable. An equivalent geometric condition is that the polar is nonzero and the only geometric components of its zero curve defined over $k$ are the three lines $xy(x+y)=0$. If $m\geqslant3$ and the quadratic part is nonzero of degree $D$, then APN on $k$ is equivalent to exceptionality whenever $2^m>(D-2)^4$. We sharpen this bound, with further reductions using common additive factors and geometric line factors. On extensions of binary dimension at least three, the composition is APN precisely when $A,B$ permute the extension field and $s$ is coprime to its binary dimension. On every such extension, the binary linear code defined by the augmented graph parity checks is permutation equivalent to the corresponding Gold code. The proof combines Galois actions on root spaces, local trace estimates, and intersection multiplicities.
\end{abstract}
\maketitle

\section{Introduction}\label{sec:intro}

Let \(k:=\mathbb F_{2^m}\), \(m\geqslant 1\), and \(k_n:=\mathbb F_{2^{mn}}\). An \emph{additive polynomial} over a field of characteristic two is a finite sum of terms \(c_i Z^{2^i}\), with coefficients in that field and $i\geqslant0$. A nonzero polynomial in one variable is \emph{monic} if its leading coefficient is one. A nonconstant polynomial in one variable is \emph{separable} if its formal derivative is nonzero. For nonconstant $g\in F[Z]$ over a field $F$, this means that the minimal polynomial of $Z$ over $F(g(Z))$ has no repeated roots: the map induces a separable extension $F(Z)/F(g(Z))$. It does not require $g$ itself to have no repeated roots. For a nonzero additive polynomial, this is equivalent to having no repeated roots in an algebraic closure, since its derivative is its linear coefficient. We consider \emph{formal quadratic polynomials} of the form
\[
 f(Z)=c+L_f(Z)+\sum_{i>j\geqslant 0} a_{ij}Z^{2^i+2^j}
\]
over $k$, where $L_f$ is additive. The displayed sum is the \emph{quadratic part}. For nonzero polynomials in several variables, degree means total degree unless a variable is specified. Polynomial identities are formal; quadratic refers to this form, not to the maximal total degree of the induced coordinate functions written as polynomials of degree at most one in each binary variable. A polynomial is \emph{almost perfect nonlinear} (APN) on a field extension $F$ of $k$ if for all $x\in F^\times$ and $b\in F$, the equation $f(y+x)+f(y)=b$ has at most two solutions $y\in F$. It is \emph{exceptional APN} if it is APN on infinitely many $k_n$. For any nonzero direction $x$, the fibers (inverse images of individual values) of $y\mapsto f(y+x)+f(y)$ are unions of disjoint pairs $y,y+x$. The \emph{differential uniformity} is the maximum size of these fibers over all nonzero directions, so two is the smallest possible value. This property is relevant to differential cryptanalysis; it also has an interpretation in terms of \emph{binary linear codes}, subspaces of $\mathbb F_2^r$ for some positive integer $r$ (cf.~\cite[Sections~1--2 and~4]{Cal}). The distinction is between constructing a function on one fixed field and classifying a single formal polynomial whose induced functions achieve the optimal differential bound on infinitely many extension fields.

The \emph{Gold monomials} are $Z^{2^s+1}$, $s\geqslant1$; a Gold degree is an integer $2^s+1$ with $s\geqslant1$. Hernando and McGuire \cite{HM} showed that the odd exponents at least three of exceptional APN monomials over $\mathbb F_2$ are the Gold and Kasami--Welch exponents, $2^s+1$ and $2^{2s}-2^s+1$ ($s\geqslant1$). For $s>1$, the Kasami--Welch exponent has $s+1$ nonzero binary digits and so is outside the formal quadratic class. Agrinsoni, Janwa and Delgado \cite[Theorem~20]{AJD} settle the case of degree $2^s+1$ ($s\geqslant1$) after constant and additive terms are discarded. We allow quadratic parts of arbitrary polynomial degree. A \emph{Frobenius power} means the polynomial $Z^{2^w}$ for an integer $w\geqslant0$. Write $\bar k$ for an algebraic closure of $k$. An irreducible plane-curve component over $\bar k$ is defined over $k$ if its irreducible equation can be chosen in $k[x,y]$. A polynomial permutes a finite field if its evaluation on that field is a bijection.

\begin{theorem}\label{thm:classification} The following are equivalent.

\begin{enumerate}[label=\textup{(\roman*)},ref=\roman*]\item\label{item:exceptional} The polynomial $f$ is exceptional APN.
\item\label{item:geometric} The \emph{polar} $P_f(x,y):=f(x+y)+f(x)+f(y)+f(0)$ is nonzero, and the only \emph{geometric components} (irreducible components over $\bar k$) of its zero curve defined over $k$ are the three lines $xy(x+y)=0$.
\item\label{item:composition} There are an integer $s\geqslant 1$ with $\gcd(s,m)=1$ and additive polynomials $A,B,L$ over $k$ such that $A,B$ permute $k$ and
\[
 f(Z)=A\!\left(B(Z)^{2^s+1}\right)+L(Z)+c .
\]
\end{enumerate}
One can take $B$ monic and separable; with this normalization, $s,A,B,L,c$ are unique. The polynomial $A$ may include a Frobenius power.
\end{theorem}

\enlargethispage{-0.5\baselineskip}Write $Q_f$ for the quadratic part. Since $f(y+x)+f(y)=Q_f(y+x)+Q_f(y)+L_f(x)$, $f$ is APN on an extension of $k$ if and only if $Q_f$ is. Thus neither the constant nor the additive terms affect exceptionality. We retain both terms to classify the formal polynomials themselves: the additive polynomial $L$ in \textup{(\ref{item:composition})} need not equal $L_f$, since $A(B(Z)^{2^s+1})$ may itself contain additive terms.

For comparison, Agrinsoni, Janwa and Delgado \cite[Theorem~20]{AJD} exclude exceptionality when the polynomial left after deleting the constant and additive terms has Gold degree and at least one further term. That result does not require the lower terms to be quadratic. In \textup{(\ref{item:composition})}, if $\deg A=2^a$ and $\deg B=2^b$, then $\deg Q_f=2^{a+b}(2^s+1)$, since the leading exponent of the composition is not a power of two. Thus if $\deg Q_f$ is odd, then $a=b=0$; with $B$ monic, $B=Z$ and $A$ is a nonzero scalar multiple of $Z$. This recovers the restriction of their classification to quadratic polynomials of Gold degree. If $\deg Q_f=2(2^s+1)$, applying Aubry, McGuire and Rodier \cite[Theorem~2.4]{AMR} to $Q_f$, which has no additive terms, excludes odd exponents in $Q_f$ under exceptionality; taking a square root then reduces to the Gold-degree case. The remark after that theorem already gives a degree-twelve example with a nonlinear additive output factor. Our classification determines both additive factors without restricting the degree of the quadratic part.

A function on a finite binary field is \emph{quadratic} if, in binary coordinates, its coordinate polynomials, written with degree at most one in each variable, have total degree at most two. Equivalently, all third additive differences vanish. Two functions on a finite field $F$ of characteristic two are \emph{CCZ equivalent} if an invertible $\mathbb F_2$-affine map of $F^2$ (a linear bijection followed by a translation) carries one graph onto the other. The name refers to Carlet, Charpin and Zinoviev \cite{CCZ}. The exceptional APN conjecture of Aubry, McGuire and Rodier \cite[p.~24]{AMR} proposes that the Gold and Kasami--Welch functions exhaust exceptional APN functions up to CCZ equivalence. In fixed-field studies, quadratic APN functions need not be CCZ equivalent to a power function, as illustrated, for instance in dimension twelve, by the binomials of Budaghyan, Carlet and Leander \cite{BCL}. Yu, Li, Ichanska and Kaleyski \cite[Sections~1--2, 4.1 and Table~1]{YLIK} classify the APN functions on $\mathbb F_{2^{10}}$ given by such quadratic parts with coefficients in $\mathbb F_2$ and $0\leqslant j<i\leqslant9$, up to CCZ equivalence. On that field, $z^{2^{10}}=z$ for every $z$. Here we instead fix a formal polynomial over $k$ and require it to be APN on infinitely many extensions of $k$, without a bound on its exponents. Theorem~\ref{thm:classification} gives one identity in $k[Z]$, with the same additive polynomials on every extension, rather than separate equivalences of functions.

Two functions $u,v:F\to F$ on a finite field of characteristic two are \emph{extended-affine equivalent} if $v=T_1\circ u\circ T_2+T_3$, where $T_1,T_2$ are invertible affine maps and $T_3$ is affine (an $\mathbb F_2$-linear map plus a constant). We abbreviate this as EA equivalence. On a field of size at least four, EA and CCZ equivalence coincide for quadratic APN functions by Yoshiara \cite[Definitions~1--2 and Theorem~1]{Yos}. For an additive polynomial $C$ over $k$, the notation $\ker C$ denotes its zero set in $\bar k$, so that its kernel on $k_n$ is $\ker C\cap k_n$.
\begin{corollary}\label{cor:extensions} For an identity of the form in \textup{(\ref{item:composition})} with $s\geqslant1$ and nonzero additive $A,B$, without assuming coprimality or permutation, APN on $k_n$ for $mn\geqslant3$ is equivalent to
\[
 \gcd(s,mn)=1,\qquad
 \ker A\cap k_n=\ker B\cap k_n=\{0\}.
\]
Whenever these conditions hold, the induced function is EA equivalent to the APN Gold monomial $Z^{2^s+1}$, via the invertible $\mathbb F_2$-linear maps $A,B$ and the affine summand $L+c$.

For any formal quadratic polynomial $f$ as above, exceptionality is equivalent to the existence of a fixed $s\geqslant1$ with $\gcd(s,m)=1$ such that on infinitely many $k_n$ with $mn\geqslant3$ and $\gcd(s,mn)=1$, the induced function is EA equivalent (equivalently, CCZ equivalent) to $Z^{2^s+1}$.
\end{corollary}

The extension criterion is proved in Section~\ref{sec:s7-5}. For the last assertion, the forward implication follows from Theorem~\ref{thm:classification} and that criterion, with fixed $s,A,B,L$. The map $(t,y)\mapsto(T_2^{-1}(t),T_1(y)+T_3(T_2^{-1}(t)))$ realizes EA equivalence as CCZ equivalence. Conversely, APN is invariant under CCZ equivalence: the linear part of the affine graph map permutes the multiplicities of nonzero differences of ordered pairs of graph points. Those multiplicities are precisely the differential solution counts when the first coordinate of the difference is nonzero, and zero otherwise. The Gold monomial is APN when $\gcd(s,mn)=1$ (see Section~\ref{sec:s7-5}), so CCZ equivalence on infinitely many such fields implies exceptionality. Both induced functions are quadratic in Yoshiara's sense \cite[Definition~2]{Yos}: their third additive differences vanish, since each Frobenius power is $\mathbb F_2$-linear and each quadratic summand is a product of two such maps; the Gold monomial has the same property. Since $mn\geqslant3$, these fields have size at least four, and Yoshiara's Theorem~1 applies.

The classification also has a coding-theoretic interpretation. For a function $u:F\to F$ on a finite binary field, let $C_u$ be the binary linear code given by the kernel over $\mathbb F_2$ of the matrix with columns $(1,z,u(z))^{\mathsf T}$ indexed by $z\in F$, using a fixed $\mathbb F_2$-basis of $F$. This is the \emph{dual code} (orthogonal complement for the standard binary dot product) of the code generated by the rows of the same matrix (cf.~\cite[Section~4]{Cal}). Its words have even \emph{Hamming weight} (the number of nonzero coordinates), and the distinct input entries exclude weight two. Four distinct columns sum to zero exactly when two distinct unordered pairs give the same nonzero input difference and the same output difference; such pairs must be disjoint, since the input difference determines the partner of each input. Thus $u$ is APN if and only if $C_u$ has no nonzero word of weight less than six. Suppose now that $f$ has the representation in Theorem~\ref{thm:classification} and that the conditions of Corollary~\ref{cor:extensions} hold on $F=k_n$, with $mn\geqslant3$. The invertible binary linear map
\[
 (\epsilon,z,w)\longmapsto
 (\epsilon,B(z),A^{-1}(w+L(z)+\epsilon c))
\]
of $\mathbb F_2\oplus F\oplus F$ sends the column indexed by $z$ to the column $(1,B(z),B(z)^{2^s+1})^{\mathsf T}$. Here $A^{-1}$ denotes the inverse of the induced linear bijection on $F$. Hence $C_f$ is equivalent by a permutation of coordinates to the code $C_{Z^{2^s+1}}$ on every such extension. Theorem~\ref{thm:classification} therefore classifies the fixed formal quadratic polynomials that yield graph-based codes with no nonzero word of weight less than six on infinitely many extensions. This does not assert a classification of all binary codes with that distance condition, or of all quadratic APN functions on a single field.

For $P_f\ne0$, factor $P_f=O(P_2(B(x),B(y)))^{2^w}$ with $w$ maximal, $B(Z)=\prod_{\beta\in\bar k:\,P_f(x,\beta)\equiv0}(Z-\beta)$ (the product over the \emph{common root space}), and $O$ additive of maximal degree over $k$, with $P_2\in k[x,y]$ additive in each variable and $P_2(Z,Z)\equiv0$. For a term $x^{2^i}y^{2^j}$ with $i>j$, its \emph{index gap} is $i-j$. Existence and uniqueness of $P_2$ up to scalar are proved below.

\begin{theorem}\label{thm:effective}
Suppose that $m\geqslant 3$ and the quadratic part of $f$ is nonzero, of ordinary degree $D$. If $\lvert k\rvert>(D-2)^4$, then $f$ is APN on $k$ if and only if it is exceptional APN, or equivalently if and only if it has the representation in Theorem~\ref{thm:classification}~\textup{(\ref{item:composition})}.
For $D\geqslant 4$, the same conclusion holds under the weaker bound
\[
 \lvert k\rvert>\frac14\left(a+\sqrt{a^2+16D-52}\right)^2,
 \qquad a=(D-4)(D-5).
\]
For $D=3$ no field-size bound is needed beyond $m\geqslant 3$. In these statements $D$ may be replaced by $\deg P_2-2^r+2$, where $P_2$ is obtained by the factorizations in Sections~\ref{sec:s7-1}--\ref{sec:s7-3} and $r$ is the greatest common divisor of $i-j$ over its nonzero terms with $i>j$.
\end{theorem}

The bounds follow in Section~\ref{sec:s7}.

\begin{proposition}\label{prop:gap} After removing the largest common output Frobenius power from a nonzero polar, write $P$ for the result. Let $h$ be the largest index gap $i-j$ among its nonzero terms with $i>j$, and $d=\log_2\deg P_y$, where $P_y$ is the partial derivative in $y$. If $h>d$, its zero curve has a geometric component defined over $k$ other than the three lines. This assertion requires no hypothesis on common additive factors. In the complementary case $h=d$, if the second condition of Theorem~\ref{thm:classification} holds, removing the common additive input and output as in Section~\ref{sec:s7} leaves a scalar multiple of $x^{2^s}y+xy^{2^s}$ for some $s\geqslant1$.
\end{proposition}

Sections~\ref{sec:s1}--\ref{sec:s3} show, under condition~\textup{(\ref{item:geometric})}, that a pair attaining the largest index gap has maximal first index. Applied to $P_2$, Sections~\ref{sec:s4}--\ref{sec:s6} then force $h=d$ and $P_2(x,y)=a(x^{2^s}y+xy^{2^s})$ with $a\in k^\times$ and $s\geqslant1$. Section~\ref{sec:s7} extracts the common additive factors and completes the proof.

\section{Galois actions on polar root spaces}\label{sec:s1}

The notation in Sections~\ref{sec:s1}--\ref{sec:s6} is local to the proof, not that of Theorems~\ref{thm:classification} and~\ref{thm:effective}. Let $\Omega:=\bar k$. \emph{Geometric factors} are irreducible factors in $\Omega[x,y]$. The polar is \emph{alternating} ($P_f(x,x)=0$) and \emph{biadditive} (additive in each variable). Write such a nonzero polynomial over $k$ as \[
 P(x,y)=\sum_{i>j\geqslant 0}a_{ij}(x^{2^i}y^{2^j}+x^{2^j}y^{2^i})
       =\sum_{i=0}^R P_i(x)y^{2^i}.
\] The \emph{support} consists of the pairs $(i,j)$ with $a_{ij}\ne0$; index extrema are taken over it. We work with \(D:=P_0=P_y\ne0\). Since $D(x),D(y)$ are relatively prime, $P$ is \emph{squarefree} in $\Omega[x,y]$ (no repeated irreducible factor). Set \[
 R:=\max i,\quad d:=\log_2\deg D,\quad
 g:=\min\{i:a_{i0}\ne0\},\quad h:=\max(i-j).
\] Let $t,T$ be the least and greatest $j$ for which $a_{h+j,j}\ne0$, and put
\[
 J:=\max\{j:a_{Rj}\ne0\},\qquad N:=R-h,\qquad K:=R-J.
\]
Thus $\deg P_R=2^J$, the largest ordinary total degree of $P$ is $2^R+2^J$, and $0\leqslant t\leqslant T\leqslant N$, with $t=0$ exactly when $h=d$. Use \[
 q:=2^h,\quad M:=2^d,\quad H:=q/M,\quad b:=2^t,\quad
 \ell:=2^N,\quad A:=\ell/b,\quad A_0:=2^{N-T}.
\]
Here $D=P_0$ is a coefficient polynomial and $A=\ell/b$ is a numerical parameter. In Section~\ref{sec:s1-3}, $B$ and $L$ denote the partial derivatives specified there. Section~\ref{sec:s5} uses its own local notation. The decomposition notation of Theorem~\ref{thm:classification} resumes before Section~\ref{sec:s7-2}.

We call $x=0$, $y=0$ and $x+y=0$ the \emph{trivial lines}. Except in Sections~\ref{sec:s4-3} and~\ref{sec:s5}, assume in Sections~\ref{sec:s1}--\ref{sec:s6} that no other geometric component of $P=0$ is defined over $k$. Two further conditions will be imposed where needed: that the common root space $\{c\in\Omega:P(x,c)\equiv0\}$ is zero, and that $P$ has no \emph{additive left factor} of degree greater than one over $\Omega$, that is, no expression $P=L(P_*)$ with $L$ additive of degree greater than one and $P_*$ alternating biadditive.

\subsection{Frobenius-stable orbits and duality}\label{sec:s1-1}

Let $x$ be transcendental, so $\Omega(x)$ is the field of rational functions in $x$ over $\Omega$. Let $V:=\ker P(x,\cdot)$ be the \emph{root space}, the space of roots of $P(x,Y)$ in $\overline{\Omega(x)}$, and let $G:=\operatorname{Aut}_{\Omega(x)}(\Omega(x)(V))$ be the Galois group of the \emph{splitting field} $\Omega(x)(V)$, the field generated by all the roots over $\Omega(x)$. Since $P_y=D(x)\ne0$, this field is a \emph{separable extension} (each element has a minimal polynomial over $\Omega(x)$ with no repeated roots in an algebraic closure).

Let the \emph{coefficient Frobenius} on $\Omega(x)$ send each coefficient $c$ to $c^{2^m}$ and fix $x$. Let $\sigma$ be a \emph{Frobenius lift}, an automorphism of $\overline{\Omega(x)}$ extending this action. On the $R$-dimensional $\mathbb F_2$-space $V$, the lift $\sigma$ normalizes $G$, and $G$ fixes $x$. The only \(\sigma\)-stable \(G\)-orbits (orbits $C$ with $\sigma C=C$) in \(V\) are \(\{0\},\{x\}\).

For a stable orbit $C$, the monic polynomial $\prod_{y\in C}(Y-y)$ lies in $k(x)[Y]$ and is irreducible over $\Omega(x)$. Clear denominators and divide by the coefficient gcd in $k[x]$. Its coefficients still have gcd one in $\Omega[x]$, since a $k[x]$-linear combination of the coefficients equal to one remains valid there. Gauss's lemma gives irreducibility in $\Omega[x,Y]$, that is, absolute irreducibility over $k$. Write $G\sigma=\{g\sigma:g\in G\}$ for the coset of $G$ consisting of these products. In particular

\begin{equation}\label{eq:global-1}
\gamma y\in Gy,\quad\gamma\in G\sigma
 \quad\Longrightarrow\quad y\in\{0,x\}.
\end{equation}

Every $\gamma\in G\sigma$ fixes exactly $0,x$; its action on the \emph{dual} $V^\vee:=\operatorname{Hom}_{\mathbb F_2}(V,\mathbb F_2)$ is $(\gamma z)(y)=z(\gamma^{-1}y)$. We use the evaluation pairing $(z,y)\mapsto z(y)$ with values in $\mathbb F_2$. The fixed space in $V^\vee$ consists of the functionals vanishing on $(\gamma-1)V$, so it has dimension $\dim\ker(\gamma-1)=1$. Write $c_\gamma$ for its nonzero vector. For $y$ in a $\sigma$-stable $G$-orbit, the number of elements $g\in G$ with $g\sigma y=y$ is $\lvert G_y\rvert$, where $G_y=\{g\in G:gy=y\}$ is the stabilizer of $y$; otherwise it is zero. The proportion of coset elements that fix $y$ is therefore $1/\lvert Gy\rvert$ in the first case and zero otherwise. Summing over $y$ gives the fixed-point averaging formula of Guralnick, Tucker and Zieve \cite[Lemma 4.2]{GTZ}: the average fixed-point count equals the number of stable orbits. Applied to the nonzero dual vectors, it shows that $C_*:=\{c_\gamma:\gamma\in G\sigma\}$ is the unique stable orbit.

\begin{lemma}\label{lem:orbit} The size of $C_*$ is a power of two. There is a linear functional on $S=\langle C_*\rangle_{\mathbb F_2}$, invariant under $G$ and $\sigma$, taking value one throughout $C_*$. Consequently a $\sigma$-invariant subspace $W\subset V^\vee$ on which $\sigma-1$ is invertible misses $C_*$.
\end{lemma}

\begin{proof} For each odd prime \(p\mid \lvert G\rvert\), choose a \emph{Sylow \(p\)-subgroup} \(P'\) of \(G\) (of order the largest power of \(p\) dividing \(\lvert G\rvert\)). Sylow conjugacy gives some \(\gamma\in G\sigma\) normalizing \(P'\). On \(V\) put \(E=\sum_{u\in P'}u\). Then $E^2=E$, $E\gamma=\gamma E$, and $E(x)=x$. On \(\ker E\) the map \(\gamma-1\) is invertible. Therefore \(c_\gamma\) vanishes there, so \(c_\gamma=c_\gamma E\) and \(P'\) fixes \(c_\gamma\). It follows that \(p\nmid \lvert C_*\rvert\). A Sylow $2$-subgroup \(T'\) is transitive on \(C_*\): the stabilizer index in \(T'\) is at least \(\lvert G\rvert_2/\lvert G_c\rvert_2=\lvert C_*\rvert\) for \(c\in C_*\), where $n_2$ denotes the largest power of two dividing $n$. Since \(S^\vee\setminus\{0\}\) has odd cardinality, \(T'\) fixes a nonzero functional on \(S\). By transitivity and the spanning property, this functional takes value one on \(C_*\). This determines the functional uniquely, hence it is invariant under \(G\) and \(\sigma\). It vanishes on \(W\cap S\), on which \(\sigma-1\) is invertible. \end{proof}

For a subspace $S$ of $V$ or $V^\vee$, its \emph{annihilator} $S^\perp$ consists of the vectors in the other space pairing to zero with $S$ under evaluation; put $x^\perp=\langle x\rangle^\perp$. The following implication uses only the linear action of $G$. Let $W\subseteq N_1\subseteq V^\vee$ be $\mathbb F_2$-subspaces with $z+W\subseteq Gz$ for every $z\notin N_1$. For the indicator function $\mathbf{1}_C$ of a $G$-orbit $C$ (one on $C$ and zero elsewhere), Fourier inversion over $\mathbb C$ gives $\mathbf{1}_C(y)=\lvert V\rvert^{-1}\sum_{z\in V^\vee}\widehat{\mathbf{1}_C}(z)(-1)^{z(y)}$, where $\widehat{\mathbf{1}_C}(z)=\sum_{v\in C}(-1)^{z(v)}$. These coefficients are constant on dual orbits. For $y\notin W^\perp$, the terms cancel on each additive coset $z+W$ outside $N_1$, and the terms from $N_1$ are unchanged on $y+N_1^\perp$. Taking $C=Gy$ gives $y+N_1^\perp\subseteq Gy$.

If also $W\subseteq x^\perp$ and both subspaces are $\sigma$-stable, then for every $\eta\in G$,
\begin{equation}\label{eq:dual-inclusion}
 W\subseteq\eta N_1\quad\text{or}\quad \eta W\subseteq N_1.
\end{equation}
Indeed put $\gamma=\eta\sigma$. If neither inclusion holds, neither $\gamma N_1^\perp$ nor $\gamma^{-1}N_1^\perp$ is contained in $W^\perp$. Two proper subspaces cannot cover $N_1^\perp$, so choose $v\in N_1^\perp$ with $\gamma v,\gamma^{-1}v\notin W^\perp$. Applying Fourier inversion at $\gamma v$ gives $\gamma v+v\in G(\gamma v)$. Applying it at $\gamma^{-1}v$ and then transporting by $\gamma$ gives $v+\gamma v\in Gv$, since $\gamma$ normalizes $G$. This contradicts \eqref{eq:global-1}: $0,x$ lie in $W^\perp$ and are fixed by $\gamma$.

\subsection{Local valuation constraints}\label{sec:s1-2}

Write the monomials of $P$ in both orientations as $x^p y^w$, with $p,w$ powers of two. A \emph{normalized discrete valuation} on a field $\mathcal F$ is a surjective map $v:\mathcal F^\times\to\mathbb Z$ with $v(ab)=v(a)+v(b)$ and $v(a+b)\geqslant\min(v(a),v(b))$, using $v(0)=+\infty$. The \emph{places} of $\Omega(x)/\Omega$ are such valuations trivial on $\Omega$: those at $x=\beta\in\Omega$ and at infinity, with parameters $x-\beta$ and $1/x$, respectively. At such a place with parameter $u$, the completion of $\Omega(x)$ is the \emph{formal Laurent series field} $\Omega((u))$, consisting of series $\sum_{j=j_0}^{\infty}a_j u^j$ with $j_0\in\mathbb Z$ and $a_j\in\Omega$. Its subring $\Omega[[u]]$ consists of series with no negative powers.

For an extended valuation $v$, the \emph{valuation ring} is $\mathcal O_v=\{a:v(a)\geqslant0\}$, with maximal ideal $\mathfrak m_v=\{a:v(a)>0\}$. An element $a$ is \emph{integral at the place} if $a\in\mathcal O_v$; its \emph{residue} $\bar a$ is its class in the \emph{residue field} $\mathcal O_v/\mathfrak m_v$. The \emph{reduction} of a polynomial with integral coefficients is obtained by reducing its coefficients. For $v(a)<0$, the \emph{pole order} is $-v(a)$. Valuations extend the base valuation unless stated otherwise. A \emph{uniformizer} has normalized valuation one. In a finite extension of a complete discretely valued field, the \emph{ramification index} $e$ is the normalized extension valuation of a base uniformizer. The extended base valuation thus has value group $e^{-1}\mathbb Z$. A valuation denominator divides $e$, here equal to the complete-field extension degree (Section~\ref{sec:s2}).

Embed the splitting field into an algebraic closure of $\Omega((u))$. Automorphisms fixing the completion permute the roots and restrict to elements of $G$. Whenever an automorphism of the local algebraic closure acts on $\Omega$ by coefficient Frobenius and fixes $x$, its restriction to the roots belongs to $G\sigma$. In a complete discretely valued field with residue field $\Omega$, a polynomial with integral coefficients and nonzero reduction has as its residual roots exactly the residues of its integral roots, counted with multiplicity. To see this, take a finite splitting extension; its residue field is still $\Omega$. For each root $\alpha$ use the factor $Y-\alpha$ if $v(\alpha)\geqslant0$, and $1-Y/\alpha$ otherwise. Each factor has nonzero reduction; their product does too. The scalar relating this product to the original polynomial is therefore a unit (has valuation zero).

For integers \(a\ne0,\ c>a\) and \(u\in k^\times\), set \(x=u z^a,\ y=z^c Y\). Divide by the smallest occurring power of \(z\). The residual additive polynomial in \(Y\) has no nonzero root over \(k\). In fact the integral root space over \(\overline{\Omega((z))}\) maps onto the residual roots. A Frobenius lift fixing \(z\) preserves valuation and acts by coefficient Frobenius on residues. A nonzero fixed residue makes Frobenius minus identity singular on the quotient and hence on the integral root space. A nonzero fixed root $Y_*$ then gives $y=z^cY_*$ fixed by the same lift, so the monic minimal polynomial of $y$ over $\Omega(x)$ is fixed by coefficient Frobenius. Clearing denominators as in Section~\ref{sec:s1-1} gives a component defined over $k$. Since $y$ is nonzero and has larger order than $x$, this is not one of the three lines. The argument also allows multiple residual roots.

At infinity put \(y=xY\) and divide by \(x^{2^R+2^J}\). The reduction is a nonzero multiple of \(Y^{2^R}+Y^{2^J}\), with unit leading coefficient. Thus all ratios \(y/x\) are integral there and their residues fill \(\mathbb F_{2^K}\). The kernel of this residue map on \(V\) contains neither \(x\) nor any nonzero fixed vector for the place-preserving lift by \eqref{eq:global-1}. Frobenius minus identity is invertible on the kernel, so every fixed residue lifts to $0$ or $x$. Thus only $0,1$ are fixed and \(\gcd(K,m)=1\).

When \(h>d\), put \(\lambda=(bq-M)/(b-1)>q\). The maximum of \(p-\lambda w\) is attained just at \((M,1),(bq,b)\). Indeed, other terms of ratio \(q\) have larger \(w\), and for \(w\geqslant 2\) of ratio at most \(q/2\) one has \(w\lambda-p\geqslant 2\lambda-q>\lambda-M\). Use the substitution $x=uz^a$, $y=z^cY$ with \(a<0\), \(c/(-a)=\lambda\). The residual equation for nonzero $Y$ becomes $a_{d,0}+a_{h+t,t}u^{bq-M}Y^{b-1}=0$ after division by $u^M Y$. As $u,Y$ range over $k^\times$, the ratio $u^{bq-M}Y^{b-1}$ ranges over the subgroup of $(2^{\gcd(m,t,h-d)}-1)$-st powers: indeed $\gcd(2^m-1,b-1,bq-M)=\gcd(2^m-1,b-1,q-M)$. If that subgroup were all of $k^\times$, some $u,Y\in k^\times$ would solve the residual equation, contrary to the preceding argument. Consequently

\begin{equation}\label{eq:global-2}
\gcd(m,t,h-d)>1,\qquad b,H\geqslant 4,\qquad K\ne t.
\end{equation}
Here $b,H\geqslant4$ follows from the first condition; moreover, $K\ne t$ because $K=t$ would contradict $\gcd(K,m)=1$ from the residue argument at infinity.

\subsection{A polynomial for the dual root space}\label{sec:s1-3}

Set \(X:=x^\ell\) and

\[
Q(X,Z):=\sum_{i=0}^R (P_i(x)Z)^{2^{R-i}},\qquad
 L(Z):=Q_X=\sum_{j=t}^T a_{h+j,j}^{2^{N-j}} Z^{2^{N-j}},
 \qquad B(X):=Q_Z=P_R(x).
\]

The exponents coming from \(x^p y^w\) are \(qp/w\) in \(X\) and \(q\ell/w\) in \(Z\). Both are positive integral powers of two since \(w/p\leqslant q\) and \(w\leqslant 2^R\). Thus \(Q\) is biadditive, \(\deg L=A\), and the least exponent of \(L\) is \(A_0\). Since \(a_{Rj}\ne0\) implies \(j\geqslant N\) and \(J\) is the largest such index, \(B(X)=P_R(x)\) has degree \(2^{J-N}=2^{h-K}=q/2^K\) in \(X\). Evaluation on \(V\) identifies the roots of \(Q(X,Z)\) equivariantly with \(V^\vee\), via \[
 \mathcal B_z(Y)=\sum_{j=0}^{R-1}\sum_{i=0}^j (zP_i(x))^{2^{j-i}}Y^{2^j}.
\] Indeed \(\mathcal B_z^2+\mathcal B_z=zP(x,Y)\) by telescoping when \(Q(X,z)=0\). Thus $\mathcal B_z(y)\in\mathbb F_2$ for $y\in V$. The formula is $\mathbb F_2$-bilinear in $(z,y)$ and commutes with the field automorphisms under consideration. For \(z\ne0\) the linear coefficient \(zD(x)\) is nonzero and the degree is less than \(\lvert V\rvert\), so evaluation cannot vanish on \(V\). Since \(Q\) has degree \(2^R\) in \(Z\) and nonzero derivative \(B(X)\), this injection is an isomorphism. The actions over $\Omega(X)$ and $\Omega(x)$ coincide: every automorphism of their common algebraic closure fixing $\Omega(X)$ fixes $x$, the unique $\ell$-th root of $X$.

At \(X=0\), \(Q/X\) reduces to \(L\). With $v_X(X)=1$, write $W:=\{z:Q(X,z)=0,\ v_X(z)\geqslant0\}$, $W_+:=\{z\in W:v_X(z)>0\}$, and $\epsilon:=\operatorname{ord}_0 B$. Then

\begin{equation}\label{eq:global-4}
\lvert W\rvert=A,\quad \lvert W_+\rvert=A_0,\qquad
 \sum_{w\in W_+\setminus0}v_X(w)=\epsilon-1.
\end{equation}

At a finite place, the order of the coefficient of $Z$ in $Q$ minus the minimum coefficient order is the sum of the positive orders of its nonzero roots, by the factorization into $Z-\alpha$ or $1-Z/\alpha$ used in Section~\ref{sec:s1-2}. At zero the minimum is one, giving the last identity. At any finite place this minimum is nonnegative.

Choose a Frobenius lift \(\sigma_0\) preserving the zero place and fixing compatible rational powers of \(x\). The coefficient action on the union of the fields $\Omega((x^{1/n}))$, $n\geqslant1$, for these compatible roots, extends to $\overline{\Omega((x))}$ and preserves valuation by completeness. Write \(V_0\) for the integral roots of \(P(x,Y)\) at zero. On \(V/V_0\) this lift has no nonzero fixed class. Otherwise a pole of order $r>0$ representing that class would have nonzero leading residue $\alpha\in k$ after multiplication by $x^r$. With $x=z^c$ for an integer $c>0$ clearing the denominator of $r$, the leading equation, with variables exchanged, is exactly the residual equation of Section~\ref{sec:s1-2} at $a=-cr$, $u=\alpha$ and $Y=1$, a contradiction.

By the pairing, \(W\subset V_0^\perp\) since every \(P_i(x)\) vanishes at zero. Thus \(\sigma_0-1\) is invertible on \(W\). In particular \(A_0\ne2\) and, when \(A>1\), \(A\geqslant 4\). By Lemma~\ref{lem:orbit} every nonzero $G$-orbit \(C\) meets \(W\) in at most \(A/2-1\) points if \(A\geqslant 4\). Indeed such an orbit and its distinct Frobenius translate meet the $\sigma_0$-stable space $W$ in disjoint sets of equal size, neither containing zero. The corresponding bound for \(W_+\) holds if \(A_0>1\).

Write $H_j(x,y):=x^{2^j}y+xy^{2^j}$ for the polar of the Gold monomial $Z^{2^j+1}$, and $P=\sum_j A_j(H_j)$, where $A_j(Z):=\sum_i a_{j+i,i}Z^{2^i}$. The finite field $k$ is \emph{perfect}, meaning that every element is a square in $k$. In the ring of additive polynomials over $k$, with composition as multiplication, division with remainder on either side follows by cancelling leading terms with scalar multiples of Frobenius powers. The \emph{right ideal} generated by the $A_j$ consists of the sums $\sum_j A_j\circ M_j$ with additive $M_j$ over $k$. A least-degree nonzero element $O$ generates this ideal: division of any element in the form $O\circ M$ plus a remainder leaves a remainder in the ideal, which must be zero by minimality (cf.~\cite[Section~2]{GGZ}). Thus
\[
 A_j=O\circ E_j,\qquad O=\sum_j A_j\circ M_j,
 \qquad \sum_j E_j\circ M_j=Z,
\]
by left cancellation of the nonzero polynomial $O$. This construction is purely algebraic and does not require the assumption on geometric components. In particular $P=O(\sum_j E_j(H_j))$. The inner polar has no additive left factor of degree greater than one, even over $\Omega$: comparison by index differences would give such a factor on every $E_j$, contradicting the last identity. Also $O$ is separable since $P_y\ne0$.

For $C(Z)=\sum_i c_i Z^{2^i}$ additive, define $C^\dagger(z):=\sum_i(c_i z)^{1/2^i}$ on $\Omega$. If $C\ne0$ and its least and largest nonzero indices are $u,v$, then $(C^\dagger(z))^{2^v}$ is a separable additive polynomial of degree $2^{v-u}$. Expansion gives $(C_1\circ C_2)^\dagger=C_2^\dagger\circ C_1^\dagger$. The coefficients at $X^{2^{h+j}}$ and $X^{2^{h-j}}$ in $Q(X,\alpha)$ are $A_j^\dagger(\alpha)^{2^R}$ and $A_j^\dagger(\alpha)^{2^{R-j}}$, respectively. Thus $Q(X,\alpha)=0$ precisely when all $A_j^\dagger(\alpha)=0$. By the two composition identities for $O$, these common roots form $\ker O^\dagger$. As $O$ is separable, it follows that
\[
 \lvert\ker Q(X,\cdot)\cap\Omega\rvert=\deg O.
\]
In particular the absence of an additive left factor of degree greater than one excludes all nonzero roots of $Q(X,Z)$ that lie in $\Omega$.

\section{Local trace bounds and power sums}\label{sec:s2}

Assume \(A\geqslant 4\). For a nonzero $G$-orbit $C$ of dual roots and each integer $j\geqslant0$, let the \emph{power sum} be $p_j:=\sum_{z\in C}z^j\in\Omega(X)$, with \(p_0=\lvert C\rvert\) in characteristic two. For \(0\leqslant j\leqslant A-2\),

\begin{equation}\label{eq:global-5}
p_j\in\Omega[X],\qquad p_j-\sum_{w\in C\cap W}w^j\in X^\epsilon\Omega[[X]]
 \quad\text{at zero}.
\end{equation}

Moreover, a root has \emph{local degree} (the degree over the completed field) at least \(A/2\) at any finite pole and \(A/2+1\) at a pole at zero.

At each place of $\Omega(X)$, the local Galois group acts through $G$ and partitions $C$ into orbits. For a pole at \(X=\beta\), put \(F=\Omega((u))\), \(u=X-\beta\), and $E=F(z)$. The extension $E/F$ is separable because $Q_Z=B(X)\ne0$. It is complete and has residue field $\Omega$. For a uniformizer $v$ of $E$, successive residue subtraction and completeness give $E=\Omega((v))$. Set \(e=\operatorname{ord}_v u\), \(a=-\operatorname{ord}_v z>0\), and \(\epsilon_\beta=\operatorname{ord}_u B\). The powers \(1,v,\ldots,v^{e-1}\) form a basis of $\Omega[[v]]$ over $\Omega[[u]]$: their orders are distinct modulo \(e\), and successive leading-term cancellation gives expansions over \(\Omega[[u]]\), by completeness and the common residue field \(\Omega\). In particular $[E:F]=e$ and $E=F(v)$. All conjugates of $v$ have $u$-valuation $1/e$, so its monic minimal polynomial $f$ is \emph{Eisenstein} at $u$: all nonleading coefficients lie in $(u)$ and $\operatorname{ord}_u f(0)=1$.

Here differentiation uses $\Omega$-linear \emph{derivations} (maps satisfying the product rule); the derivation of a rational-function field extends uniquely to a separable algebraic extension. Differentiating $f(v)=0$ gives $\delta:=\operatorname{ord}_v f'(v)=\operatorname{ord}_v(du/dv)$: when differentiating the coefficients of $f$ with respect to $u$, the derivative of its constant coefficient is a unit, and all terms containing a positive power of $v$ vanish modulo $v$.

For $b=B_b(v)\in E$, $\deg B_b<e$, Lagrange interpolation at the distinct roots $v_i$ of $f$ gives $B_b(T)=\sum_i B_b(v_i)f(T)/((T-v_i)f'(v_i))$. For separable $E/F$, the \emph{trace} $\operatorname{Tr}_{E/F}(c)$ sums the images of $c$ under all $F$-embeddings $E\hookrightarrow\bar F$. The coefficient of $T^{e-1}$ is therefore $\sum_i B_b(v_i)/f'(v_i)=\operatorname{Tr}_{E/F}(b/f'(v))$. For this coefficient $b_{e-1}$, the basis gives $e\operatorname{ord}_u b_{e-1}+e-1\geqslant\operatorname{ord}_v b$; taking $b=f'(v)c$ yields
\[
 \operatorname{ord}_u\operatorname{Tr}_{E/F}(c)
 \geqslant \left\lfloor\frac{\delta+\operatorname{ord}_v c}{e}\right\rfloor
 \qquad(c\ne0),
\]
with infinite order allowed for a zero trace.

Differentiating \(Q(X,z)=0\) gives \(L(z)dX=B(X)dz\). The order of \(L(z)\) is \(-Aa\), while that of \(dz/dv\) is at least \(-a-1\). Thus
\[
 \delta\geqslant e\epsilon_\beta+(A-1)a-1.
\]
The trace of \(z^j\) therefore has order at least \(\epsilon_\beta\) for \(j\leqslant A-2\). Integral roots form full local orbits and contribute integral traces; at zero their sum is precisely the sum over \(C\cap W\). This proves \eqref{eq:global-5}.

To bound \(e\), write $1/z$ as a polynomial in $v$ over $\Omega[[u]]$. For each other conjugate \(z'\), with corresponding uniformizer \(v'\), the difference \(1/z-1/z'\) is divisible by \(v-v'\) in the valuation ring of a common splitting field. Thus, in units of \(\operatorname{ord}_v\),
\[
 \delta\leqslant\sum_{z'\ne z}\operatorname{ord}_v(1/z-1/z')
 \leqslant e(\epsilon_\beta-\mu)+2(e-1)a,
\]
where $\mu$ is the minimum order in $u$ of the coefficients of $Q$. Indeed the distinct differences $z-z'$ are nonzero roots of $Q$, and Section~\ref{sec:s1-3} bounds the sum of their positive orders by $e(\epsilon_\beta-\mu)$. Comparing the bounds gives
\[
 (A+1-2e)a\leqslant1-e\mu.
\]
Hence $e\geqslant A/2$, with equality possible only if $a=1$ and $\mu=0$. If all the coefficients of $Q$ vanish at $\beta$ (in particular at zero), then $\mu>0$ and $e\geqslant A/2+1$.

At infinity normalize the valuation by $v_\infty(X)=-1$. For a pole of order $n>0$ the maximum of \((p+\ell n)/w\) over the ordered terms must occur at least twice. When \(h=d\) the pair \((q,1)\) uniquely maximizes it. Thus there are no poles and all the power sums in \eqref{eq:global-5} are constant. When \(h>d\) only \(q+\ell n/b\) and \(M+\ell n\) can be maximal. The remaining terms with \(w\geqslant2\) and \(p/w<q\) are bounded by \(q/2+\ell n/2\), strictly below the larger one. Hence any pole has order \[
 n_0=\frac{q-M}{A(b-1)} .
\] For $0\leqslant j\leqslant A-2$ with $p_j\ne0$, we have $\deg p_j\leqslant j n_0$ and also

\begin{equation}\label{eq:global-6}
\deg p_j\leqslant \max\{0,\lfloor \deg B-(A-1-j)n_0\rfloor-1\}.
\end{equation}

Indeed take \(u=1/X\). Now \(dX=u^{-2}du\) and \(a=en_0\), so \(\delta-ja\geqslant e(2-\deg B)+(A-1-j)a-1\). The trace inequality and \(\lfloor(r-1)/e\rfloor=\lceil r/e\rceil-1\) for integral \(r\) give order at least \(1-\deg B+\lceil(A-1-j)n_0\rceil\) for the trace of each pole. Integral roots already contribute integral traces, yielding \eqref{eq:global-6}.

\section{The largest index gap occurs at the maximal index}\label{sec:s3}

Assume \(T<N\). Now \(A\geqslant A_0\geqslant 4\) by Section~\ref{sec:s1}, and \(\epsilon>1\). We prove that

\begin{equation}\label{eq:global-7}
p_j'=0\qquad(1\leqslant j\leqslant A-3,\ j\text{ odd}).
\end{equation}

For $h=d$, the power sums are constant by Section~\ref{sec:s2}. Suppose $h>d$, and write $L(Z)=\sum_{i=N-T}^{a}\lambda_i Z^{2^i}$, where $A=2^a$. Since $Bz'=L(z)$ for each dual root $z$, for odd $1\leqslant j\leqslant A-3$ we obtain

\begin{equation}\label{eq:global-8}
 Bp_j'=\sum_i\lambda_i p_{2^i+j-1}
 =\left(\sum_i\lambda_i^{1/2}p_{2^{i-1}+(j-1)/2}\right)^2.
\end{equation}

All indices inside the square are at most $A-2$. We first show that $p_0,\ldots,p_{A/2-1}$ are squares in $\Omega[X]$. If $K<t$, for odd $j\leqslant A/2-1$ the degree of the right side, if nonzero, is at most
\[
 (A+j-1)n_0<3q/(2(b-1))\leqslant 2q/b\leqslant\deg B.
\]
Thus $p_j'=0$ and $p_j$ is a square in $\Omega[X]$, since $\Omega$ is perfect. The even-indexed power sums satisfy $p_{2j}=p_j^2$.

If $K>t$, then $\deg B\leqslant q/(2b)$, so $An_0>3\deg B/2$ by $H\geqslant4$. By \eqref{eq:global-6}, the nonzero power sums with index at most $A/2-1$ have degree less than $(\deg B)/4$, and those with index less than $A/4$ are constant. If $p_{k'}$ is the first nonconstant power sum in this range, then $A/4\leqslant k'\leqslant A/2-1$. Put $j=4k'-A+1$ in \eqref{eq:global-8}. Since $N-T\geqslant2$, we obtain
\[
 Bp_j'=\left(\sum_i\lambda_i^{1/4}p_{k'-A/4+2^{i-2}}\right)^4.
\]
The right side has degree less than $\deg B$ if nonzero, so the sum vanishes. Its highest-index term is $\lambda_a^{1/4}p_{k'}$, and the others are constant, a contradiction. This proves the assertion since $K\ne t$ by \eqref{eq:global-2}.

If some $p_{k'}$ with $k'\leqslant A-2$ is not a square, take the first such index; then $k'\geqslant A/2$. Put $j=2k'-A+1$ in \eqref{eq:global-8}. Since $j<k'$, we have $p_j'=0$. Taking square roots in that identity expresses $p_{k'}$ as a constant linear combination of earlier power sums, all squares, a contradiction. This proves \eqref{eq:global-7}.

Choose a nonzero \(z\in W_+\) with least positive order \(\tau\). Let \(C=Gz\), \(S_0=C\cap W\), \(S_+=C\cap W_+\) and \(s=\lvert S_0\rvert\). By Lemma~\ref{lem:orbit} and Section~\ref{sec:s1-3}, \(s\leqslant A/2-1\) and \(\lvert S_+\rvert\leqslant A_0/2-1\). For $j=2r+1\leqslant A-3$, $0\leqslant r\leqslant s-1$, the derivative of the difference in \eqref{eq:global-5} lies in $X^{\epsilon-1}\Omega[[X]]$. Extend the derivation to the separable local splitting field and use $Bw'=L(w)$ and \eqref{eq:global-7}: \[
 v_X\left(\sum_{w\in S_0} L(w)w^{2r}\right)\geqslant 2\epsilon-1.
\] The polynomial $\prod_{w\in S_0\setminus\{z\}}(Y-w^2)$ has integral coefficients and degree $s-1$; taking the corresponding linear combination of the preceding sums isolates $L(z)\prod_{w\ne z}(z^2-w^2)$, of order at least $2\epsilon-1$. But $L(z)$ has order $A_0\tau$. The positive differences $z-w$ comprise $\lvert S_+\rvert-1$ distinct nonzero members of $W_+$, leaving $A_0-\lvert S_+\rvert$ others of order at least $\tau$. By \eqref{eq:global-4} the order of the isolated product is at most \[
 A_0\tau+2\big(\epsilon-1-(A_0-\lvert S_+\rvert)\tau\big)<2\epsilon-1.
\] This contradiction proves \(T=N\).

\section{\texorpdfstring{Reduction in the case $h=d$}{Reduction in the case h=d}}\label{sec:s4}

\subsection{Comparison of dual roots at zero and infinity}\label{sec:s4-1}

Assume $h=d$ and $N=T>0$. Then $t=0$, so $A=\ell\geqslant4$ and $A_0=1$; hence $L$ is separable. Write $U:=\ker L$. The reduction of $Q/X$ at zero is $L$, and that of $Q/X^{q^2}$ at infinity is $L(Z)^q$ from the terms of ratio $q$. The reduction at infinity has degree $q\ell=2^R$. By the root count of Section~\ref{sec:s1-2}, each $\alpha\in U$ has one integral lift at zero and $q$ at infinity, accounting for all the dual roots at infinity.

For a root of order \(0<s=v_\infty(\zeta)<q\), the negatives of the term valuations in \(Q(X,\zeta)\) are \(q(p-\ell s)/w\). If \(w\leqslant\ell\), then \(p/w\leqslant q\) and \(\ell/w\geqslant1\); if \(w>\ell\), then \(p\leqslant q\ell\). In either case this quantity is strictly less than \(q(q-s)\) except at \((p,w)=(q\ell,\ell)\), which attains it, a contradiction. Thus two lifts of the same residue differ by an element of order at least \(q\).

Suppose some lift \(z\) of \(\alpha\in U\) has \(v_\infty(z-\alpha)<q\), and let \(s_0>0\) be the least such order. In the local splitting field choose $\pi$ of order $s_0$. The residue $d_\alpha:=\overline{(z-\alpha)/\pi}$ is independent of the lift, since two lifts differ by a root of order at least $q>s_0$. Addition of lifts shows that $d_\alpha$ defines an $\mathbb F_2$-linear map on $U$, nonzero by the choice of $s_0$. For a nonzero $G$-orbit \(C\), let \(I\subset U\) be the residues of \(C\cap W\) at zero, and \(n_\alpha\in\mathbb F_2\) the parity of the number of its members above \(\alpha\) at infinity. Then \(0\notin I\), \(\lvert I\rvert\leqslant A/2-1\), and by \eqref{eq:global-5} and constancy of the power sums,
\[
 \sum_{\alpha\in U}n_\alpha\alpha^j=\sum_{\alpha\in I}\alpha^j
 \qquad(0\leqslant j\leqslant A-2).
\]
Here the zeroth powers are one. For a finite $\mathbb F_2$-subspace $S$ of a field of characteristic two, the \emph{subspace polynomial} $F_S(Z)=\prod_{s\in S}(Z-s)$ is additive: adjoining a basis vector $v$ replaces the root polynomial $F$ by $F^2+F(v)F$. Lagrange interpolation of $Z^j$ at $S$ gives $\sum_{s\in S}s^j/F_S'(s)=0$ for $0\leqslant j\leqslant\lvert S\rvert-2$ by comparing coefficients of $Z^{\lvert S\rvert-1}$. Since $F_S'$ is a nonzero constant, the power sums vanish in these degrees. The Vandermonde matrix $(\alpha^j)_{0\leqslant j\leqslant A-2,\,\alpha\in U}$ has rank $A-1$, so its kernel is spanned by the all-ones vector. Consequently $n_\alpha=1_I(\alpha)+\eta$, where $1_I$ is the indicator of $I$ with values in $\mathbb F_2$ and $\eta\in\mathbb F_2$ is constant.

For \(j=2r+1\), \(0\leqslant r\leqslant A/2-2\), subtract $\sum_{\alpha\in U}n_\alpha\alpha^j$ from the constant power sum, divide by \(\pi\), and reduce again. Terms of second or higher order in \(z-\alpha\) vanish after division because \(s_0>0\). The result is \(\sum_{\alpha\in U}n_\alpha\alpha^{2r}d_\alpha=0\). For an indeterminate $\xi$, the elements $\alpha+\xi d_\alpha$ form an $\mathbb F_2$-subspace of $\Omega(\xi)$ of size $A$: the constant term recovers $\alpha$. The coefficient of $\xi$ in its vanishing power sum of degree $2r+1$ is $\sum_{\alpha\in U}\alpha^{2r}d_\alpha$. This is zero, so the contribution of $\eta$ vanishes. Hence
\[
 \sum_{\alpha\in I}\alpha^{2r}d_\alpha=0\qquad(0\leqslant r\leqslant A/2-2).
\]
Vandermonde inversion at the distinct squares of the at most \(A/2-1\) residues gives \(d_\alpha=0\) on \(I\). Varying \(C\) gives the same conclusion on all of \(U\) (including zero by linearity), a contradiction. Therefore every deviation has order at least $q$, and $Q(X,\alpha)=Q(X,z-\alpha)$ is integral at infinity because $p\leqslant q\ell$. It is a polynomial divisible by $X$, hence zero. The reverse inclusion follows from $Q_X=L$. By Section~\ref{sec:s1-3}, the common additive left factor has degree $\lvert U\rvert=\ell$; in particular $N=0$ if $P$ has no additive left factor of degree greater than one.

\subsection{\texorpdfstring{The common root space when $R=h=d$}{The common root space when R=h=d}}\label{sec:s4-2}

For $R=h=d$, a term of index gap $h=R$ can only have indices $(i,j)=(R,0)$, so $a_{R,0}\ne0$ and $P_R$ is separable. We claim
\[
 \ker P_R=\{\beta\in\Omega:P(\beta,y)\equiv0\}.
\]
The inclusion from right to left follows by comparing coefficients. If \(P_R(\beta)=0\) but \(P(\beta,y)\not\equiv0\), every geometric factor remains nonzero as a polynomial in $y$ after setting $x=\beta$. The product of their leading coefficients in \(y\), counting multiplicities, is \(P_R\). Since \(\beta\) is a simple zero of $P_R$, only one leading coefficient vanishes there. The entire drop in $y$-degree, from $q$ to at most $q/2$, occurs in that factor, so its $y$-degree is at least $q/2$. It is not one of the three line factors. Because \(y\) and \(x+y\) also divide \(P\), there is at most one nontrivial factor of degree at least \(q/2\) in \(y\). It is therefore preserved by coefficient Frobenius, a contradiction. The common root space has dimension $J$ over $\mathbb F_2$, since $P_R$ is separable of degree $2^J$. In particular, if the common root space is zero, then \(P_R=a_{R,0}x\), or \(J=0\).

\subsection{Polars of Gold degree}\label{sec:s4-3}

Here we allow other components defined over $k$. Assume $R=h=d$ and $J=0$ (in particular, this holds if $\deg P$ is odd), and scale $P$ so that the coefficient of $x^qy$ is one. The highest homogeneous part \(x^qy+xy^q\) equals $x\prod_{\alpha\in\mathbb F_q}(y-\alpha x)$, a product of distinct lines. The \emph{leading forms} (the homogeneous parts of highest total degree) of the geometric factors are therefore pairwise coprime. All factors occur with multiplicity one. We use the comparison of degrees of homogeneous parts in Agrinsoni, Janwa and Delgado \cite[Theorem~7]{AJD}. If lower terms occur, let $\delta$ be the least positive difference between a factor's degree and that of a nonzero lower homogeneous part. The highest-degree lower homogeneous part of $P$ has degree $q+1-\delta$: modulo the leading form of a factor attaining $\delta$, its correction times the other leading forms is nonzero by coprimality and the smaller degree of the correction. Since the lower terms have degree at most $q/2+q/4$, we have $\delta\geqslant q/4+1$ ($R=1$ has no lower terms).

Each nonhomogeneous factor has degree at least $\delta$, so at most three can occur, since the three lines divide $P$. Suppose none is defined over $k$. They form a single orbit of length $p'=2$ or $3$ under coefficient Frobenius. Moreover $p'\mid R/\gcd(R,m)$: that iterate fixes every linear factor of the highest homogeneous part up to scalar, and these determine the geometric factors uniquely by coprimality. This is the descent by leading forms in Agrinsoni, Janwa and Delgado \cite[Theorem~9 and Lemma~7]{AJD}; Aubry, McGuire and Rodier \cite[Lemma~2.1]{AMR} give an analogous argument with a reduced component at infinity. Let \(n\) be their common degree and \(U\) the product of the homogeneous factors. Then
\[
 P=U\prod_{i=1}^{p'}(A_i+C_i+\cdots),
\]
where \(A_i\) has degree \(n\) and \(C_i\ne0\) is homogeneous of degree \(n-\delta\). We have \(\delta\leqslant n\leqslant(q-2)/p'\). Therefore \(q+1-\delta=q/2+b'\) with \(b'\) a power of two, \(2\leqslant b'\leqslant q/4\).

If \(p'=2\), then \(2\delta>n\), so the homogeneous part of degree \(q+1-2\delta=2b'-1\) is \(UC_1C_2\ne0\). This odd degree is the sum of two distinct powers of two only if \(b'=2\). It follows that \(n=\delta=q/2-1\), both \(C_i\) are constant, and \(U\) is a scalar multiple of \(xy(x+y)\). As \(R\) is even, take \(\alpha\in\mathbb F_4\setminus\mathbb F_2\). The part of degree \(q/2+2\) vanishes at \((1,\alpha)\) because \(\alpha^{q/2}=\alpha^2\). But that part is \(U(A_1C_2+C_1A_2)\), which is nonzero there: exactly one of the two leading forms vanishes at \((1,\alpha)\). This is a contradiction.

If \(p'=3\), the bound $\delta\leqslant(q-2)/3$ forces $b'=q/4$, since $b'\leqslant q/8$ would give $\delta\geqslant3q/8+1$. Now $3\delta>2n$, so a drop of $3\delta$ requires lower terms from all three factors, each of drop exactly $\delta$. The part of degree $q+1-3\delta=q/4-2$ is therefore $U\prod_i C_i\ne0$. The inequalities rule out \(R=3\); thus \(3\mid R\) implies \(R\geqslant6\). But \(q/4-2\) has \(R-3\geqslant3\) ones in its binary expansion, again impossible. Thus any lower term forces a nonhomogeneous factor defined over $k$ of degree at least $\delta$. If only the three lines are defined over $k$, then $P$ is a scalar multiple of $x^qy+xy^q$.

\section{\texorpdfstring{The case $h>d$: a unique largest gap}{The case h>d: a unique largest gap}}\label{sec:s5}

The notation in this section is local, and components other than the three lines may be defined over $k$.

Let \(k\) be finite of characteristic two, \(\Omega=\bar k\), and \[
 f(X)=\sum_{i>s\geqslant 0}a_{is}X^{2^i+2^s},\qquad
 P(X,Y)=f(X+Y)+f(X)+f(Y)=\sum_{i=0}^R P_i(X)Y^{2^i},
 \qquad P_0P_R\ne0 .
\] All coefficients lie in \(k\); only pairs with nonzero coefficients are included. Assume that the largest index gap $h$ occurs only at $(R,t)$, where $h>d$ and $t\geqslant1$. Put \[
 \begin{gathered}e:=2^t,\quad q:=2^h,\quad n:=eq,\quad D:=P_0,\\ M:=\deg D=2^d,\quad c:=[X^M]D,\quad a:=a_{R,t}.\end{gathered}
\] Thus \(2\leqslant M\leqslant q/2\). Set \(E:=\ker_\Omega D,\ U:=\ker_\Omega P_R\).

\begin{proposition}\label{prop:unique} Under the hypotheses of this section, there is a geometrically irreducible component of $P=0$ defined over $k$ other than the three lines $xy(x+y)=0$. More precisely, if $e\geqslant 4$ and $U\subseteq E$, one geometric factor has degree greater than three quarters of the total degree.
\end{proposition}
\begin{proof}
If $e=2$, assuming the absence of such a component contradicts \eqref{eq:global-2}. We therefore suppose $e\geqslant 4$. First suppose that there is a \(\beta\in U\setminus E\). At this point let \(r_1=\max\{i:P_i(\beta)\ne0\}<R\), \(c_1=R-r_1\). Write \(V\) for the generic roots of \(P(x,Y)\), \(G\) for the Galois group of its splitting field over \(\Omega(x)\), and \(T_1\) for the integral roots at this place. The polynomial $P(\beta,Y)$ has degree $2^{r_1}$ and derivative $D(\beta)\ne0$, so is separable. Hence \(\lvert T_1\rvert=2^{r_1}\), by the root count of Section~\ref{sec:s1-2}, and \(0,x\in T_1\).

Use $Q$ from Section~\ref{sec:s1-3}, here in the variable $U_1=x^e$ since the largest gap occurs only at $(R,t)$. Its derivatives are $Q_{U_1}=aZ$ and $Q_Z=P_R(x)$. The pairing identifies the roots of $Q$ with $V^\vee$ equivariantly. All these roots are integral: the leading coefficient in $Z$ is $D(x)^{2^R}$, a unit because $D(\beta)\ne0$. The dual roots of positive valuation, including zero, annihilate \(T_1\) under this pairing, and form \(T_1^\perp\) because zero has multiplicity \(2^{c_1}\) in the reduction. In the parameter $U_1-\beta^e=(x-\beta)^e$, the linear coefficient has order one since its derivative in $U_1$ is $a$. The coefficients $P_{R-i}(x)^{2^i}$ of $Z^{2^i}$ have order at least one for $0<i<c_1$ and zero for $i=c_1$. At a nonzero root of order $s>0$, only the linear and $2^{c_1}$ terms can attain the minimum, so $1+s=2^{c_1}s$. The $2^{c_1}-1$ such roots have order $1/(2^{c_1}-1)$. The valuation denominator divides each local orbit length over $\Omega((U_1-\beta^e))$. Since there are only $2^{c_1}-1$ such roots, the local group acts transitively on them through $G$. It is then transitive on the nonzero classes in \(V/T_1\) as well, since every element acts by an invertible linear map, whose dual has equally many fixed vectors, and averaging counts the orbits.

Each nonzero coset of $T_1^\perp$ in the dual root space has a common nonzero residue $\alpha$. Every irreducible factor in $\Omega[U_1,Z]$ corresponding to an orbit meeting that coset vanishes at $(\beta^e,\alpha)$ upon specialization. Since $Q_{U_1}(\beta^e,\alpha)=a\alpha\ne0$, only one factor can vanish there. Thus the coset lies in a single dual orbit (fixing $U_1=x^e$ forces an automorphism to fix its unique $e$-th root $x$). The Fourier argument in Section~\ref{sec:s1-1}, applied with $W=N_1=T_1^\perp$, gives $y+T_1\subseteq Gy$ for $y\notin T_1$. Transitivity on the nonzero classes in $V/T_1$ now puts the whole complement of $T_1$ in one orbit, of size at least $2^{R-1}$. Since zero forms a separate orbit, there cannot be another orbit of this size. Coefficient Frobenius fixes it, yielding a geometric factor defined over \(k\) by clearing the denominators of the product of $Y-y$ over that orbit. Its orbit contains neither $0$ nor $x$ and therefore gives the required component.

Thus assume \(U\subseteq E\). Put $r:=\lvert U\rvert$ and $\ell:=\log_2 r$. We will use only the bound $r\leqslant M/2$, which holds because $D$ is the square of a polynomial of degree $M/2$. No hypothesis on common additive factors is needed.

\subsection{Roots of positive valuation at infinity}\label{sec:s5-1}

Write \(X=1/x\) locally, use \(v(X)=1\), and put \[
 B:=\frac{q-M}{e-1},\qquad
 \lambda:=q+B,\qquad A:=\lambda-M=eB,\qquad \rho:=\lambda-q/4 .
\] In particular \(e\lambda=A+n\). Write \(K_\infty:=\Omega((X^{1/(e-1)}))\), with value group \(\Lambda=(e-1)^{-1}\mathbb Z\).

Use ordered terms \(b x^p y^w\) of \(P(x,y)\), so both \((p,w)=(2^i,2^s)\) and its reverse occur with coefficient \(b=a_{is}\). Set \[
                         \Delta=w\lambda-p-A .
\] Exactly \((M,1)\) and \((n,e)\) have \(\Delta=0\). For $w=1, p<M$ we have $\Delta=M-p\geqslant 1$. For \(w>1\) outside \((n,e)\) one has \(p/w\leqslant q/2\), so \[
                         \Delta/w\geqslant (B+M)/2>1 .
\] The substitution $H=X^\lambda Z$ in $X^{-A}P(x,H)$ has reduction $cZ+aZ^e$. By Hensel's lemma (a simple root of the reduction lifts uniquely over the complete valuation ring, and $c\ne0$ here), its $e$ residual roots lift uniquely to roots in $K_\infty$; by the root count of Section~\ref{sec:s1-2}, these account for all roots with $v(H)\geqslant\lambda$. The $e-1$ nonzero lifts have valuation exactly $\lambda$.

\subsection{The remaining roots at infinity}\label{sec:s5-2}

Write \(P_R(Y)=a_* C(Y)^e\), with $C$ monic separable additive of degree $r=\lvert U\rvert=2^\ell$, since the smallest power in $P_R$ is $e$. Put \[
 S=q/r=2^{h-\ell},\qquad
 P_*(x,y)=P(x,y)-
 a_*\left(C(x)^{n/r} C(y)^e+C(x)^e C(y)^{n/r}\right).
\] Here \(S\geqslant 4\). All terms with an exponent $n$ in either variable have been canceled. The subtracted terms have both exponents divisible by \(e\) and all gaps at most \(h\), with equality only between exponents \(n,e\). Thus \(P_*\) has the same coefficient \(D\) of \(y\), all its index gaps are less than \(h\), and its total degree is at most \(3n/4\), since it is alternating.

The highest homogeneous part of $P$ is $a_*(x^Sy+xy^S)^{er}$, giving the $S+1$ directions $\mathbb P^1(\mathbb F_S)$, each with multiplicity $er$. Fix a finite direction \(u\in\mathbb F_S\), and choose any solution of

\begin{equation}\label{eq:local-1}
C(y_0)=u^r C(x).
\end{equation}

If \(u\ne0\), then \(v(y_0)=-1\) and \(y_0/x\) has residue \(u\). For \(u=0\) the solutions are constants. The \(r\) choices of \(y_0\) differ by the constants in \(U\). By \eqref{eq:local-1} the subtracted expression vanishes at \((x,y_0)\), since \(n/r=eS\). Thus \(P(x,y_0)=P_*(x,y_0)\) has order at least \(-3n/4\).

Writing \(y=y_0+H\), we get the reduction \[
              X^n P(x,y_0+H)\bmod\mathfrak m=P_R(H)
\] over the complete field containing \(y_0\). The zero residue has multiplicity $e$, so exactly $e$ roots satisfy $v(H)>0$ by Section~\ref{sec:s1-2}. The roots are distinct since $P_Y=D(x)\ne0$. These disjoint sets of $e$ roots, one for each choice of $y_0$, account for all $Ser=n$ roots over the $S$ finite directions. In particular, with $y_0=0$, there are exactly $e-1$ nonzero roots of positive valuation, all of valuation $\lambda$ by the preceding subsection.

For \(v(H)>0\) we actually have \(v(H)\geqslant q/4\). Indeed, suppose that \(0<v(H)<q/4\). The term \(a x^n H^e\) has order \(e\,v(H)-n<-3n/4\). Every other term with \(w\geqslant e\) has strictly greater order, since \(p\leqslant n\) and the pair \((n,e)\) is excluded. For \(w<e\), the gap bound gives \(p\leqslant qw\leqslant n/2\), so the order is at least \(-n/2\). Thus the indicated term is uniquely of least order, contrary to \(P(x,H)=P(x,y_0)\). Set \(Z=X^{-\lambda}H\). We obtain

\begin{equation}\label{eq:local-2}
v(Z)\geqslant -\rho,\qquad
   \sum_{(p,w)\ \mathrm{in}\ P} b X^\Delta Z^w=F,\qquad
   F=X^{-A}P_*(x,y_0).
\end{equation}

To describe $K_0=\Omega((1/x))(y_0)$, apply additive polynomial division to \eqref{eq:local-1}. In an equation $F(x)+G(y)=0$, if $\deg F\geqslant\deg G>0$, choose $H$ to be a nonzero scalar multiple of a Frobenius power so that $F+G\circ H$ has smaller degree than $F$. Such a choice exists over $\Omega$. The change $(x,y)\mapsto(x,y+H(x))$ is its own inverse. Whenever both additive polynomials are nonzero, interchange coordinates if necessary and cancel a leading term. Each cancellation either eliminates one of the polynomials or strictly decreases the sum of their degrees. The equation thus reduces to one in a single coordinate, which is constant on each component. The inverse changes express $x,y_0$ as additive polynomials in the free coordinate $z$, up to constants, and give $\Omega(x,y_0)=\Omega(z)$.

Since $x$ is nonconstant, a translation of $z$ absorbs the constant in $x=D_*(z)$. Since $C$ is separable, $\Omega(z)/\Omega(x)$ is separable, so $D_*$ has nonzero linear coefficient. Write $r_0=\deg D_*$, a power of two. Since $z$ has a pole, $K_0$ is the completion of $\Omega(x,y_0)=\Omega(z)$ at $1/z=0$, hence $K_0=\Omega((1/z))$. Write $x=z^{r_0}u_0$ with $u_0$ a unit of $K_0$. By Hensel's lemma $u_0$ has an $(e-1)$-st root in $K_0$. Since $\gcd(e-1,r_0)=1$, adjoining $x^{-1/(e-1)}$ is equivalent to adjoining $z^{-1/(e-1)}$. Hence
\[
                   K_0K_\infty=\Omega((z^{-1/(e-1)})).
\]

\subsection{Truncated solutions of the dual equation}\label{sec:s5-3}

The finite descending construction below supplies the truncated solutions used in Section~\ref{sec:s5-4}. For $u^r\ne u^M$, distinct classes modulo elements of the form $b^2+b$ give conjugacy of the $e$ roots near a center in that section. Section~\ref{sec:s5-5} uses the resulting grouping of roots to bound intersections and descend the unique large factor.

For a nonzero rational number $\theta=2^j u_1/v_1$ with odd integers $u_1,v_1$, let $v_2(\theta):=j$ be its \emph{$2$-adic valuation}. Put $v_2(0)=+\infty$ and $2^{+\infty}=+\infty$. For each of the $e$ distinct solutions $l_0\in\Omega$ of $a l_0+c^e l_0^e=0$, we construct

\begin{equation}\label{eq:local-3}
l=X^{e\lambda}\sum_{n/4<j\leqslant  e\lambda}\mu_j X^{-j},\qquad
 j\in\Lambda,\quad j\leqslant  2^{v_2(j)}\lambda\quad(\mu_j\ne0),
\end{equation}

with $\mu_{e\lambda}=l_0$ and $j\leqslant  e\lambda-1$ for all other indices $j$ with $\mu_j\ne0$, such that

\begin{equation}\label{eq:local-4}
v\left(\sum_{(p,w)\ \mathrm{in}\ P}(b X^\Delta l)^{n/w}\right)\geqslant n\rho .
\end{equation}

All $n/w$ are powers of two, so the sum lies in $K_\infty$. Since $(e-1)\lambda=eq-M$ is even, $j=e\lambda$ has $2^{v_2(j)}\geqslant e$ and is admissible. Dividing by $X^{n\lambda}$ gives the contribution $(b\mu_j)^{n/w}X^{-qj'}$ from $\mu_j X^{e\lambda-j}$, where
\[
 j'=\frac e w\xi,\qquad \xi=j-(n-p).
\]
Because $p$ and $n$ are powers of two with $p\leqslant  n$, we have $2^{v_2(\xi)}\geqslant \min(2^{v_2(j)},p)$. Moreover $\xi\leqslant  j$ and $\xi\leqslant  A+p\leqslant \min(e,p)\lambda$: the latter bound follows from $A+n=e\lambda$ and $(A+p)/p\leqslant  A+1\leqslant \lambda$. Hence $\xi\leqslant  2^{v_2(\xi)}\lambda$, giving $j'\leqslant  2^{v_2(j')}\lambda$. If $j'>n/4$, then $2^{v_2(j')}>n/(4\lambda)>1/2$ since $e\geqslant 4$ and $\lambda<2q$. The only possible additional denominator is a power of two, so $j'\in\Lambda$.

For $w>e$, a positive $j'$ is at most $j/2$, and hence at most $e\lambda-1$. For $w\leqslant e$, put $s=e\lambda-j$; then $e\lambda-j'=e(\Delta+s)/w\geqslant s$. Equality holds only for $(n,e)$ or for $(M,1)$ when $s=0$. The two contributions at $j=j'=e\lambda$ sum to $(a l_0+c^e l_0^e)^q=0$. Every other contribution from the initial exponent with $w\leqslant e$ has $e\lambda-j'=e\Delta/w\geqslant 1$ by Section~\ref{sec:s5-1}.

Thus the indices above $n/4$ stay in the prescribed finite set, including the bound on noninitial indices. Below $e\lambda$, only $(n,e)$ preserves the index. Hence the coefficient of $X^{-qj}$ is $(a\mu_j)^q$ plus an expression in coefficients with larger indices. The $q$-th power map is bijective on $\Omega$, so in decreasing order there is a unique choice of the remaining coefficients cancelling these terms. Since $n\lambda-qn/4=n\rho$, this proves \eqref{eq:local-4}. The construction is $\mathbb F_2$-linear.

\subsection{Local conjugacy of roots}\label{sec:s5-4}

Assume $u^r\ne u^M$, and put $L=K_0K_\infty$, $L'=L(Z)$ for one of the $e$ roots near $y_0$. Put $\wp(T)=T^2+T$; for $b$ in either $L$ or $L'$, write $[b]$ for its class in the corresponding quotient of additive groups $L/\wp L$ or $L'/\wp L'$. Since $[b^2]=[b]$ and every exponent $w$ divides $n$, \eqref{eq:local-2} gives, in $L'/\wp L'$,
\[
 [lF]=\left[Z^n\sum_{(p,w)\ \mathrm{in}\ P}(bX^\Delta l)^{n/w}\right].
\]
By \eqref{eq:local-4} and $v(Z)\geqslant -\rho$, the displayed representative is integral in $L'$. Hensel's lemma over the algebraically closed residue field shows that every integral element is in $\wp L'$, as required.

Next we prove that these $e$ classes are distinct. Since $u^r\ne u^M$, we have $u\ne0$. Thus in $L=\Omega((\tau))$, $\tau=z^{-1/(e-1)}$, both $x$ and $y_0$ have pole order $(e-1)r_0$. For an exponent $j$ in \eqref{eq:local-3} and a term $b x^p y^w$ of $P_*$, the contribution to $lF$ is $\mu_j b x^\xi y_0^w$, with $\xi=j-(n-p)$ as above. Except for $j=e\lambda$ and $\{p,w\}=\{M,1\}$, we show that its class in $L/\wp L$ has a representative of pole order at most $(e-1)r_0\lambda$.

Since $p+w\leqslant 3n/4$, we have $\xi+w<j\leqslant  2^{v_2(j)}\lambda$. Also $\xi+w\leqslant  A+p+w$. If $\min(p,w)=1$, then $p+w\leqslant M$ unless $\max(p,w)=M$, in which case $j\leqslant e\lambda-1$ for the terms under consideration. In both cases $\xi+w\leqslant\lambda=A+M$. Otherwise, putting $b_0=\min(p,w)\geqslant 2$ and using the strict gap bound of $P_*$, we obtain
\[
 \frac{\xi+w}{b_0}\leqslant \frac{A+p+w}{b_0}\leqslant  A/2+q/2+1\leqslant \lambda.
\]
Put $b_1=\min(2^{v_2(j)},p,w)$. Then $\xi+w\leqslant b_1\lambda$, while $\xi/b_1\in\Lambda$ (since $j/b_1\in\Lambda$ and $b_1\mid n-p$) and $w/b_1\in\mathbb Z$. The $b_1$-th root of $\mu_j b x^\xi y_0^w$ thus belongs to $L$, represents the same class in $L/\wp L$, and has pole order at most $(e-1)r_0\lambda$.

\enlargethispage{-\baselineskip}When \(l_0\ne0\), the two remaining terms together are \[
                    T_0=l_0 c\left(x^\lambda y_0+x^{A+1}y_0^M\right).
\] In the separable extension $L/K_0$, the derivatives of $x^\lambda,x^A$ vanish since their odd $(e-1)$-st powers are even powers of $x$. Since \(C'\) is a nonzero constant, \eqref{eq:local-1} gives \(dy_0/dz=u^r D_*'(z)\). Hence \[
             \frac{dT_0}{dz}=l_0c\,D_*'(z)x^A(u^r x^M+y_0^M).
\] Here \(D_*'\) is a nonzero constant, and the leading term survives by \(u^r\ne u^M\). This derivative has pole order \((e-1)r_0\lambda\) in \(\tau\). As \(z=\tau^{-(e-1)}\), the derivative with respect to \(\tau\) has pole order \((e-1)r_0\lambda+e\). As only odd exponents survive differentiation and $(e-1)\lambda=eq-M$ is even, the largest odd pole order in \(T_0\) is

\begin{equation}\label{eq:local-6}
(e-1)(r_0\lambda+1).
\end{equation}

After replacing the other terms by the representatives just constructed, the resulting Laurent series has a nonzero coefficient at the odd pole order in \eqref{eq:local-6} and pole order at most $(e-1)r_0(\lambda+1)$. If it were $b_*^2+b_*$ for $b_*\in L$, then the pole order of $b_*$ would be at most half this bound, strictly below \eqref{eq:local-6}. Neither $b_*$ nor its square, which has only even exponents, could contribute at that odd pole order. Thus every nonzero $l_0$ gives a nonzero class, and linearity gives distinctness.

Write $y=y_0+X^\lambda Z$. The extension $L'/L$, with $L'=L(y)$, is separable since $P_Y=D(x)\ne0$. By valuation invariance the conjugates of $y$ lie in $y+\mathcal H$, where $\mathcal H\subset K_\infty$ consists of zero and the $e-1$ roots of positive valuation in Section~\ref{sec:s5-1}. Since $\mathcal H\subset K_\infty\subset L$, the extension $L'/L$ is normal and hence Galois. The map $\gamma\mapsto\gamma y-y$ embeds its group in $\mathcal H$. The kernel of $L/\wp L\to L'/\wp L'$ injects into $\operatorname{Hom}(\operatorname{Gal}(L'/L),\mathbb F_2)$: the class of $b^2+b\in L$, $b\in L'$, gives $\gamma\mapsto\gamma b-b\in\mathbb F_2$. Changing the representative by $d_0^2+d_0$ with $d_0\in L$ changes $b$ by $d_0$ up to an element of $\mathbb F_2$. Thus the homomorphism is well defined, and it is zero exactly when $b\in L$. The Galois group is an elementary abelian $2$-group of order at most $e$. Its binary dual has the same cardinality. Since the kernel contains the $e$ constructed classes, both bounds are equalities: $[L':L]=e$ and these classes exhaust the kernel. The $e$ roots are therefore conjugate over $L$ and lie on one geometric component over $\Omega$.

\subsection{Intersection multiplicities and descent}\label{sec:s5-5}

In a fixed finite direction, roots near distinct centers $y_0$ differ by a unit, since the centers differ by a nonzero constant. Two distinct roots near the same center differ by a nonzero root of $P(x,H)=0$ of positive valuation, which is exactly $\lambda$ by Section~\ref{sec:s5-2}. The differences of the corresponding ratios $y/x$ therefore have $X$-valuations $1$ and $1+\lambda$, respectively. Interchanging $x,y$ gives the same valuations in the vertical direction.

The polynomial is squarefree since its partial derivatives $D(x),D(y)$ are relatively prime. Put $N=er(S+1)$, and partition its geometric factors into any two nonempty products $F_1,F_2$. By the product rule, $D(x),D(y)\in(F_1,F_2)$. At a common affine point $(x_0,y_0)$, the \emph{intersection multiplicity} is the $\Omega$-dimension of $\Omega[x,y]_{(x-x_0,y-y_0)}/(F_1,F_2)$, where the subscript means that polynomials nonzero at $(x_0,y_0)$ are inverted. The sum over all common affine points, $\dim_\Omega\Omega[x,y]/(F_1,F_2)$, is at most $\dim_\Omega\Omega[x,y]/(D(x),D(y))=M^2$.

For finite slope $u$, use $X=1/x$, $Y=y/x-u$, and put $f_i=X^{\deg F_i}F_i(1/X,(Y+u)/X)$, the \emph{dehomogenization} of the homogenized $F_i$ in this chart. Their reductions at $X=0$ have orders of vanishing $m_u,er-m_u$ in $Y$ at $Y=0$. The monic polynomials $G_i$ formed from the roots with zero residue have these degrees by Section~\ref{sec:s1-2}, and coefficients in $\Omega[[X]]$ by local Galois invariance and integrality. Monic division and reduction give $f_i=G_i H_i$ with $H_i(0,0)\ne0$. If either $G_i=1$ the contribution is zero. Otherwise multiplication by $G_2$ on the free $\Omega[[X]]$-module $\Omega[[X]][Y]/(G_1)$ has nonzero determinant $\prod_{G_1(\alpha)=0}G_2(\alpha)$, by evaluation at its distinct roots. The quotient by the image is $\Omega[[X]][Y]/(G_1,G_2)$, of finite \emph{length} (the maximum number of strict steps in a chain of submodules) and supported at $(X,Y)$ since the $G_i$ reduce to powers of $Y$. Localization at $(X,Y)$ and $(X,Y)$-adic completion (the inverse limit of quotients of the module by its multiples by powers of this ideal) preserve its length and give the quotient of $\Omega[[X,Y]]$ by $(f_1,f_2)$, since the $H_i$ are units there. This length is the local intersection multiplicity. Diagonalizing the matrix over $\Omega[[X]]$ gives this length as the determinant valuation, the sum of the $X$-valuations of differences between roots of $G_1$ and $G_2$. Interchange $x,y$ for the vertical direction.

Put $d_i=\deg F_i$ for $i=1,2$. The multiplicities $m_u$ of the leading form of $F_1$ satisfy $\sum_u m_u=d_1$. By Cauchy--Schwarz, the contribution of one per pair of roots, summed over the $S+1$ directions, is at most $d_1d_2/(S+1)$, with equality only when all $m_u$ are equal. The extra contribution of $\lambda$ per pair near the same center is at most $re^2\lambda/4$ per direction, attained only if each center has $e/2$ roots in each product. It can occur only in the vertical direction or when $u^r=u^M$, by Section~\ref{sec:s5-4}. Since $0<d-\ell<h-\ell$, there are at most $1+2^{\gcd(d-\ell,h-\ell)}\leqslant 1+\sqrt S\leqslant 1+S/2$ such directions.

B\'ezout's theorem therefore gives
\[
\begin{aligned}
 \frac{S d_1d_2}{(S+1)e^2r^2}
 &\leqslant \frac{M^2}{e^2r^2}+(1+S/2)\frac{\lambda}{4r}\\
 &\leqslant \frac{S^2}{64}+\frac{(1+S/2)(4S-2)}{12}\\
 &=\frac{3S(S+1)}{16}-\frac{(S-4)(S-8)}{192}.
\end{aligned}
\]
Here $2\leqslant M/r\leqslant S/2$, $e\geqslant4$, and $\lambda/r=S+(S-M/r)/(e-1)\leqslant(4S-2)/3$. Since $S$ is a power of two at least four, $d_1d_2\leqslant 3N^2/16$. Equality requires equal $m_u$ and maximal extra contributions in all counted directions, including the vertical one. The vertical direction then has $m_u=er/2$. Since all $m_u$ are equal, $d_1=d_2=N/2$, which gives $d_1d_2=N^2/4$ rather than $3N^2/16$. Consequently $d_1d_2<3N^2/16$ for every partition. If all factors had degree at most $3N/4$, partition them into two products of degrees between $N/4$ and $3N/4$: choose a factor in this range, or accumulate smaller factors until reaching $N/4$. Their product of degrees would be at least $3N^2/16$, a contradiction. The unique factor of degree greater than $3N/4$ is invariant under coefficient Frobenius after scaling so that the coefficient of a fixed monomial occurring in it is one, and is not a line.

In each case the resulting component is defined over $k$ and is not one of the three trivial lines. This proves the proposition. \end{proof}

\section{\texorpdfstring{The case $h>d$: a repeated largest gap}{The case h>d: a repeated largest gap}}\label{sec:s6}

Use the hypotheses and notation of Sections~\ref{sec:s1}--\ref{sec:s2}. Assume only the three trivial lines are geometric components defined over \(k\), $P$ has zero common root space and no additive left factor of degree greater than one over $\Omega$, and \(h>d\), \(t<T=N\). Recall that $L=Q_X$ and put $a:=a_{h+t,t}$, $c:=a_{d,0}$. We use \(\sigma=\sigma_0\) at zero. We have \(A\geqslant 4\) by Section~\ref{sec:s1-3}, \(H,b\geqslant 4\) and \(K\ne t\) by Section~\ref{sec:s1-2}. Here \(L\) and \(B\) are separable, their linear coefficients both equal to \(a_{R,T}\). Thus each member of \(W\setminus0\) is a unit.

\subsection{Noninvariance of the integral dual root space}\label{sec:s6-1}

At infinity, a strictly positive valuation \(s<q/2\) of a dual root is impossible. For the scaled negative valuations \((p-\ell s)/w\), the term \((q\ell,\ell)\) gives \(q-s>q/2\). Every other term has either $p/w\leqslant q/2$, or $p/w=q$ and $w<\ell$, so its value is strictly smaller. The leading residue \(\alpha\) of a pole for compatible rational powers of \(X\) satisfies \((a\alpha)^{2^{R-t}}+(c\alpha)^{2^R}=0\) from the two terms of minimal valuation in Section~\ref{sec:s2}. Thus \(\alpha^{b-1}=a/c^b\).

Suppose \(W\) is \(G\)-invariant. By Lemma~\ref{lem:orbit}, \(W\) misses the unique stable nonzero dual orbit. Hence every lift has no nonzero fixed vector on \(W\), and every nonzero \(G\)-orbit in \(W\) has size at most \(A/2-1\) (compare it with its distinct Frobenius image). By the local degree bound in Section~\ref{sec:s2}, every root of \(W\) is integral at every finite place.

The subspace polynomial $\prod_{w\in W}(Z-w)$ has the form \[
 F_W(Z)=Z^A+\sum_{i<\log_2 A} C_i(X)Z^{2^i},
 \qquad C_0=\prod_{0\ne w\in W}w.
\] Its coefficients lie in $\Omega[X]$ by $G$-invariance and integrality at all finite places. At infinity, any strictly positive valuation in \(W\setminus0\) is at least \(q/2\) by the preceding paragraph. The sum of all possible pole orders is at most \((A-1)n_0<q/(b-1)\leqslant q/3\). Thus a positive valuation would make the nonzero polynomial \(C_0\) vanish at infinity, impossible. All nonzero members are therefore units or poles of order \(n_0\). At least one is a pole: otherwise all conjugates of each root in $W$ are integral everywhere by $G$-invariance. Each monic minimal polynomial then has coefficients in $\Omega$, contrary to the absence of nonzero constant dual roots.

Let $W_\infty\subset W$ consist of the roots integral at the chosen place at infinity. It is stable under a Frobenius lift there. The quotient \(W/W_\infty\) maps injectively by $w\mapsto\overline{X^{-n_0}w}$ into an $\mathbb F_2$-subspace of a scalar multiple of \(\mathbb F_b\), by the equation for $\alpha$. It is nonzero and has no nonzero vector fixed by the induced Frobenius: invertibility of \(\sigma_\infty-1\) on \(W\) for that lift implies its invertibility on any invariant subspace and quotient. It cannot have dimension one. Writing \(v=\dim W_\infty\) and \(u=\log_2 A\), we have \(2\leqslant u-v\leqslant t\). It follows that

\begin{equation}\label{eq:global-I.3}
\deg C_0=(A-2^v)n_0,
 \qquad \frac{q}{2b}<\deg C_0<\frac{q}{b}.
\end{equation}

Indeed the number of poles is at least \(3A/4\) and at most \(A(1-1/b)\). The lower bound follows from \(H\geqslant 4\) and \(3A n_0/4\geqslant 9q/(16(b-1))>q/(2b)\); the upper bound follows from \(A(1-1/b)n_0=(q-M)/b<q/b\). No assumption \(H\geqslant b\) is needed.

Write \(\lambda_0=[Z]L\ne0\). Differentiating \(F_W(w)=0\) and substituting \(B w'=L(w)\) shows that \(B(F_W)_X+C_0 L\) vanishes on \(W\). Its degree in $Z$ is $A$, with leading coefficient $a^A C_0$, since $(F_W)_X$ has degree less than $A$ in $Z$. As it vanishes on all $A$ distinct roots of $F_W$, it equals $a^A C_0 F_W$. In particular \[
 B C_0'=C_0(a^A C_0+\lambda_0).
\] Since \(\deg C_0>0\), the right side has degree \(2\deg C_0\) and \(C_0'\ne0\). Hence \(\deg C_0+1\leqslant \deg B\leqslant 2\deg C_0\). By \eqref{eq:global-I.3} this puts \(\deg B\) strictly between \(q/(2b)\) and \(2q/b\), forcing \(K=t\), impossible. Thus \(W\) is not \(G\)-invariant.

\subsection{Distinct dual orbits}\label{sec:s6-2}

Since $W$ is not $G$-invariant, some $z\notin W$ and $w\in W$ satisfy $z+w\notin Gz$. Otherwise the hypothesis of \eqref{eq:dual-inclusion} holds with $N_1=W$: the space $W$ is stable under $\sigma$ and annihilates $x$. Since $W$ and $\eta W$ have equal dimension, either inclusion in \eqref{eq:dual-inclusion} gives equality, contrary to Section~\ref{sec:s6-1}.

For any such pair \((z,w)\), put \(p=-v_X(z)>0\), \(\alpha=\overline{X^p z}\), with $a,c$ as above. Set \(\Delta=\max(1+Ap,\ell p+1/H)\). The integral polynomial \[
X^{-1}Q(X+X^\Delta Y,z+Uw)
\] has reduction

\begin{equation}\label{eq:global-P.9}
L(\bar w U)+\chi_1 a^A\alpha^A Y+\chi_2 c^{\ell H}\alpha^{\ell H}Y^H,
\end{equation}

where $\chi_1,\chi_2$ are the indicators of the first and second entries attaining the maximum, respectively. Fractional powers may be chosen in the algebraic closure of the completion. To verify \eqref{eq:global-P.9}, expand by biadditivity and use \(Q(X,z)=0\). The three remaining terms before division by \(X\) are
\[
 Q(X,Uw),\qquad Q(X^\Delta Y,z),\qquad Q(X^\Delta Y,Uw).
\]
The first, after division by \(X\), reduces to \(L(\bar w U)\). In the third, every monomial in the increment of \(X\) has order at least \(\Delta>1\), since \(w\) is integral. Hence the third contributes nothing to the reduction.

For the second term, a monomial \(X^kZ^j\) arising from \(x^{2^f}\) in \(P_i\) has \(j=2^{R-i}\) and \(k=j2^f/\ell\), both positive integral powers of two. Its order is \(k\Delta-jp\). If \(k=1\), then \(i-f=h\); the largest possible \(j\) is \(A\), attained only at \(i=h+t,f=t\). Thus only that term can have order one. If \(f=0\), then \(j=\ell k\) and \(k=2^{h-i}\geqslant H\), with equality only for \(i=d\). Its order is \(k(\Delta-\ell p)\geqslant k/H\). Finally, if \(f\geqslant 1\) and \(k\geqslant 2\), then \(j\leqslant\ell k/2\). When \(\ell p<1\) the first entry in the maximum gives \(\Delta-\ell p/2>1/2\); when \(\ell p\geqslant 1\) the second gives the same strict inequality. Hence \(k\Delta-jp>1\). The two possible terms of order one have coefficients \(a^A\alpha^A\) and \(c^{\ell H}\alpha^{\ell H}\), respectively. This proves the reduction formula. The condition $z+w\notin Gz$ implies that the pair has \(w\ne0\), and \(\bar w\ne0\) because \(L\) is separable and reduction is injective on \(W\).

If only the first entry attains the maximum, \eqref{eq:global-P.9} is linear in $Y$ with constant leading coefficient. If only the second attains it, it is Eisenstein in $Y$ at the prime $U$ of $\Omega[U]$: the leading coefficient is a nonzero constant, all intermediate coefficients are zero, and the constant coefficient $L(\bar w U)$ is divisible by $U$ but not by $U^2$. In either case the reduction is irreducible over $\Omega(U)$ and, by its constant leading coefficient and Gauss's lemma, in $\Omega[U,Y]$. The roots $z,z+w$ belong to distinct irreducible factors over $\Omega(X)$, by $z+w\notin Gz$ and the equality of the actions over $\Omega(X)$ and $\Omega(x)$ proved in Section~\ref{sec:s1-3}. Take the corresponding irreducible factors in $\Omega[X,Z]$, obtained by clearing denominators and dividing by the coefficient gcd in $\Omega[X]$. The affine substitution is invertible over the field containing $X^\Delta,z,w$, since $w\ne0$ and $X^\Delta\ne0$. Divide each transformed factor of $Q$ by a nonzero coefficient of least valuation; it then has integral coefficients and nonzero reduction. All coefficients lie in a finite extension of $\Omega((X))$. The nonzero reductions have nonzero product, so the reductions multiply to \eqref{eq:global-P.9} up to a nonzero scalar. The two specified factors vanish at $(U,Y)=(0,0)$ and $(1,0)$, respectively, so both have nonconstant reductions. This contradicts irreducibility. Thus both entries attain the maximum, giving

\begin{equation}\label{eq:global-P.10}
\rho:=\ell p=\frac{b(H-1)}{(b-1)H}.
\end{equation}

For a pole of order $\theta$ with respect to $v_x$, the monomial orders in $X$ are $k(1-\theta/2^f)$. If $1<\theta<2$, only the terms with $f=0$ have negative orders, all distinct, so cancellation is impossible. If $0<\theta<1$, the least orders for $f=0$ and $k=1$ are $H(1-\theta)$ and $1-\theta/b$, respectively, each attained once. Terms with $f\geqslant 1$ and $k\geqslant 2$ have order greater than one. These two orders must coincide, giving $\theta=b(H-1)/(bH-1)$. But $bH-1>(b-1)H$, so $\rho$ in \eqref{eq:global-P.10} exceeds that fraction, and $\rho<b/(b-1)<2$. The only remaining possibility is $\rho=1$, which gives $H=b$. We conclude that

\begin{equation}\label{eq:global-P.11}
{h-d=t,\quad v_x(z)=-1\text{ whenever }z\notin W,\ w\in W,\ z+w\notin Gz.}
\end{equation}

\subsection{An invariant subspace of the polar root space}\label{sec:s6-3}

The goal is to identify a globally invariant subspace from the local orbit bounds. We exclude nonzero alternating biadditive relations of smaller total degree than $P$ on nonlinear components and identify the roots in orbits of bounded size with roots from lines. Section~\ref{sec:s6-4} uses Fourier inversion to exclude nonzero Frobenius-stable orbits on the quotient; Section~\ref{sec:s6-5} uses the local Galois action and low-degree sums to produce one, a contradiction.

Under the hypotheses of this section, no nonzero alternating biadditive polynomial of smaller total degree than $P$ vanishes on a geometric component of $P=0$ of degree greater than one.

On such a component use its \emph{function field} $F=\Omega(x,y)$, the fraction field of the quotient of $\Omega[x,y]$ by the component's irreducible equation. Neither coordinate is constant: vertical or horizontal components would come from the common root space (the only possibilities are the two axes, which are linear). The degrees of the projections to the $x$- and $y$-lines are the field degrees $[F:\Omega(x)]$ and $[F:\Omega(y)]$, respectively. Both field extensions are separable: by the product rule the partial derivatives of the component's defining factor in $y$ and $x$ are nonzero in $F$, since $P_y=D(x)$ and $P_x=D(y)$ are nonzero there. Extend $d/dx$ to the separable extension $F/\Omega(x)$. Differentiating $P(x,y)=0$ gives \(r:=dy/dx=D(y)/D(x)\). If $r\in\Omega$, every image $y'$ of $y$ under an $\Omega(x)$-embedding of $F$ into $\overline{\Omega(x)}$ satisfies $D(y')=rD(x)$, so $y'+y\in\ker D\subset\Omega$. Since $P(x,y'+y)=0$, this difference belongs to the common root space. Thus every such image equals $y$ and, by separability, $[F:\Omega(x)]=1$. Since $D(y)=rD(x)$ has no finite pole, neither does $y\in\Omega(x)$. Thus $y\in\Omega[x]$ and comparison of polynomial degrees (with $r\ne0$) gives $\deg y=1$, so $y=\alpha x+\beta$ for $\alpha,\beta\in\Omega$, $\alpha\ne0$. This contradicts the degree assumption on the component. Hence \(r\) is nonconstant.

For every alternating biadditive relation \(Q_*(x,y)=0\) on the component, its coefficient \(A_*(x)=[Y]Q_*(x,Y)\) of \(Y\) satisfies \(A_*(y)=r A_*(x)\). The space of such coefficients has dimension at most one over \(\Omega\). Otherwise eliminate the lowest coefficients to obtain two nonzero coefficients with distinct least indices \(p<q'\). All indices are positive since an alternating biadditive polynomial has no diagonal term. Take their \(2^p\)-th roots \(L,M_1\) as polynomials. Then \[
 \rho=L(y)/L(x)=M_1(y)/M_1(x),\qquad \rho^{2^p}=r,
\] where \(L'\ne0\) and \(M_1'=0\). The second ratio gives $\rho'=0$; differentiating $L(y)=\rho L(x)$ and cancelling the nonzero constant $L'$ gives $r=\rho$. The equality \(r^{2^p}=r\) contradicts nonconstancy.

Choose a nonzero alternating biadditive relation of least total degree, denoted \(P_*\). Its coefficient of \(Y\) is nonzero, since otherwise taking its square root decreases the degree. For any other nonzero relation \(Q_*\), its degree is at least that of \(P_*\) by minimality. Cancel its coefficient of \(Y\) by subtracting a scalar multiple of \(P_*\). If the difference is nonzero, its symmetry and vanishing coefficient of \(Y\) make it a square of an alternating biadditive relation, whose degree is strictly less than that of \(Q_*\). Induct on total degree, starting with the zero relation: the square root of the difference is an additive polynomial in $P_*$, so its square plus the subtracted scalar multiple is again one. In particular $P$ is a scalar multiple of $P_*$ by the hypothesis on its additive left factors. Thus no nonzero smaller relation can vanish on a component of \(P=0\) of degree greater than one. This argument is over \(\Omega\) and requires the absence of an additive left factor of degree greater than one over \(\Omega\), not just over \(k\).

We now consider roots with bounded orbit size. A root is \emph{integral over} $\Omega[x]$ if it satisfies a monic polynomial in $\Omega[x][Y]$.

The \emph{normalization} of an integral (equivalently, reduced and irreducible) projective curve (Stacks Project, Tags \href{https://stacks.math.columbia.edu/tag/01OJ}{01OJ} and \href{https://stacks.math.columbia.edu/tag/01ON}{01ON}) is induced on affine opens (open subschemes isomorphic to the spectrum of a ring, Tag \href{https://stacks.math.columbia.edu/tag/01II}{01II}) by the inclusion of the coordinate ring (the ring of global regular functions on the affine open) into its integral closure in the function field. This integral closure consists of the elements of the function field integral over the coordinate ring (Stacks Project, Tags \href{https://stacks.math.columbia.edu/tag/035N}{035N}, \href{https://stacks.math.columbia.edu/tag/035P}{035P}). Over a perfect field, the source of the normalization is the \emph{smooth projective model}, a smooth projective curve with the same function field (Tags \href{https://stacks.math.columbia.edu/tag/0BXR}{0BXR}, \href{https://stacks.math.columbia.edu/tag/0BXX}{0BXX}).

\begin{lemma}\label{lem:subspace} Let $P$ have zero common root space and no additive left factor of degree greater than one over $\Omega$, $V=\ker P(x,\cdot)$ in an algebraic closure of $\Omega(x)$, and $G$ the Galois group of its splitting field over $\Omega(x)$. Suppose that for some integer $r\geqslant 1$ the set
\[
 U=\{y\in V:\lvert Gy\rvert\leqslant r\}
\]
is an $\mathbb F_2$-subspace, and every root in this set is integral over $\Omega[x]$. Suppose also that all roots of $P(x,Y)$ have order at infinity at least $-1$ in units where $v(x)=-1$, and $\dim U<R$. Then

\begin{equation}\label{eq:global-R.1}
U=\mathbb F_{2^e}x,\qquad e=\gcd\{i-j:a_{ij}\ne0\}.
\end{equation}

\end{lemma}

\begin{proof} The monic polynomial \(F_U(x,Y)=\prod_{y\in U}(Y-y)\) lies in \(\Omega[x,Y]\): its coefficients are $G$-invariant and integral at all finite places. It is additive in $Y$ by the subspace polynomial construction in Section~\ref{sec:s4-1}. In $\Omega(x)[Y]$ its monic irreducible factors correspond to the $G$-orbits of size at most \(r\); integrality ensures that these are also irreducible plane factors, without extra vertical factors. Since the common root space is zero, the axes are the only vertical and horizontal components of $P=0$.

The component corresponding to a nonzero root in \(U\) has nonconstant \(y\) because the common root space is zero, and the degree \(n\) of the projection to \(x\) is \(\lvert Gy\rvert\leqslant r\). On its smooth projective model, at each pole of $y$, the coordinate $x$ has a pole of at least the same order by the finite integrality and the assumed infinity bound. Since the degree of either projection is the sum of the pole orders of the corresponding coordinate, the projection to $y$ has degree at most $n$. By symmetry the transpose component belongs to $P=0$ and its projection degree is at most $r$, so its roots belong to $U$. Transposition therefore permutes the non-axis factors of $F_U$; multiplication by $x$ accounts for the two axes. Thus \(xF_U(x,Y)\) and its transpose have the same irreducible factors, each with multiplicity one. Transposing twice shows that the scalar relating them has square one, so the two polynomials are equal in characteristic two.

Consequently \(xF_U(x,Y)\) is additive in both variables, and alternating since \(x\in U\). Its degree in either variable is \(\lvert U\rvert\), using symmetry and monicity. With \(\dim U<R\), its total degree is at most \(2\lvert U\rvert\leqslant 2^R<\deg P\). It vanishes on every component belonging to \(F_U\), so the minimal-degree argument forces them to be lines. Each line other than an axis has the form \(y=\lambda x+c\). In \(P(x,\lambda x+c)=P(x,\lambda x)+P(x,c)\), the first summand has only exponents \(2^i+2^j\) with \(i>j\), while the second is additive in \(x\). Their supports are disjoint. Hence both vanish; the hypothesis on the common root space gives \(c=0\). For any nonzero polar, comparison of its distinct exponents $2^i+2^j$ shows that $P(x,\lambda x)\equiv0$ precisely when $\lambda\in\mathbb F_{2^e}$, where $e$ is the gcd of the index differences in its support. The roots $y=\lambda x$ have orbit size one and belong to $U$. This proves \eqref{eq:global-R.1}. \end{proof}

Continue with the notation of Section~\ref{sec:s6-2}. Put \(H_1=W^\perp\). In $P(x,x^{-1/q}Y)$ every coefficient has nonnegative order, and exactly the terms with $w/p=q$ survive. The reduction is $A_h(Y^q)$ of full degree and multiplicity $bq$ at zero, with $A_h$ from Section~\ref{sec:s1-3}. Thus every root has order at least \(-1/q\), and exactly \(bq\) have strictly larger order, including zero. For such a root \(y\) and an integral dual root \(z\in W\), each summand in the pairing of Section~\ref{sec:s1-3} has strictly positive valuation: \(v_x(P_i)\geqslant 2^i/q\) by the gap bound and \(v_x(y)>-1/q\). The pairing takes values in $\mathbb F_2$, hence is zero. These roots therefore belong to \(H_1\), and \(\lvert H_1\rvert=2^R/A=bq\) gives equality. Reduction of \(P(x,Y)/x\) gives \(D(Y)\), of degree \(M\), so \(\lvert V_0\rvert=M\).

By \eqref{eq:global-P.11}, \(H=b\) and \(q=Mb\). The valuation parameter from Section~\ref{sec:s1-2} is then \((bq-M)/(b-1)=M(b+1)\). Put \(r=1/(M(b+1))\). Under $y=x^{-r}Y$, a term $x^p y^w$ has coefficient of order $p-rw$. If $p=1$, then $w\leqslant M$; if $w/p=q$, then $p\geqslant b$. These give orders at least $1-rM=b(1-rq)=b/(b+1)$, with equality only for $(1,M)$ and $(b,bq)$, respectively. All other terms have $p\geqslant2$ and $w/p\leqslant q/2$, hence order at least $2-rq>b/(b+1)$. After division by the corresponding power of \(x\), the reduction is \(cY^M+aY^{bq}\). Its degree \(bq\) counts the roots with order at least \(-r\), and its multiplicity \(M\) at zero counts those with strictly larger order. Since \(r<1/q\) and \(V_0\) has size \(M\), these two sets are exactly \(H_1\) and \(V_0\), respectively.

The nonzero roots of this reduction satisfy \(Y^{M(b^2-1)}=c/a\). Over \(\Omega\) they form a scalar multiple of \(\mathbb F_{b^2}^\times\), each with multiplicity \(M\), hence exactly \(M\) lifts by the root reduction count. The reduction map \(y\mapsto\overline{x^r y}\) from \(H_1\) to the residual root space is linear over \(\mathbb F_2\), with kernel \(V_0\).

Let $I$ be the image on $V$ of the Galois group of the splitting field over $\Omega((x))$. The \emph{inertia group} is the kernel of the action on the residue field. Here all elements of the local Galois group fix the residue field $\Omega$, so $I$ is the image of the inertia group. Extend a local automorphism $\gamma$ to the local algebraic closure. Since $(x^r)^M=x^{1/(b+1)}$, we have $\gamma(x^r)=\zeta x^r$ with $\zeta^{b+1}=1$. Since $\gamma$ fixes residues, $\overline{x^r\gamma(y)}=\zeta^{-1}\overline{x^r y}$. Hence any orbit in $H_1\setminus V_0$ has at most $M(b+1)$ elements, and the valuation denominator $M(b+1)$ divides its local degree. Equality follows: all $b+1$ multipliers occur, and the orbit contains all $M$ lifts of each of its residues. In particular the induced action on $H_1/V_0$ is the full cyclic group of order $b+1$.

The $\mathbb F_2$-span of a multiplicative coset of the \((b+1)\)-st roots of unity in the residual root space is that entire space. Indeed the multiplicative order of \(2\) modulo \(b+1\) (the least positive exponent giving residue one) is \(2t\): it divides \(2t\), and any proper divisor is at most \(t\), whereas \(2^j-1<b+1\) for \(j\leqslant t\). A primitive \((b+1)\)-st root therefore generates \(\mathbb F_{b^2}\) over \(\mathbb F_2\), and its powers span that field. Differences of lifts of the same residue give all of \(V_0\). The local orbit spans \(H_1\), since its span contains the kernel of reduction and maps onto the image. The action on $H_1/V_0$ is therefore \emph{irreducible}: its only invariant subspaces are zero and the whole quotient.

Put $U=\bigcap_{\eta\in G}\eta H_1$. It is a proper invariant subspace of $H_1$ by noninvariance of $W$. The spanning result implies $U\subseteq V_0$, so $\lvert U\rvert\leqslant M$. Every orbit outside $U$ contains a root outside $H_1$, whose valuation is $-1/q$ and local degree is divisible by $q$. Since $M<q$, we obtain

\begin{equation}\label{eq:global-R.3}
U=\{y\in V:\lvert Gy\rvert\leqslant M\}=\{y\in V:\lvert Gy\rvert<q\}.
\end{equation}

At a finite point, with $v$ extending the base valuation, suppose a root $y$ of $P(x,Y)$ has $v(y)=-r<0$. The term $P_R(x)y^{2^R}$ must have valuation at least that of some nonzero term $P_i(x)y^{2^i}$ with $i<R$. Since $v(P_i)\geqslant 0$, this gives
\[
 2^{R-1}r\leqslant  (2^R-2^i)r\leqslant  v(P_R)\leqslant \ell.
\]
The last inequality uses $T=N$: the smallest $j$ with $a_{Rj}\ne0$ is $N$, so $P_R$ is the $2^N$-th power of a separable additive polynomial. Thus $0<r\leqslant 2/q$. Writing $r$ in lowest terms, its denominator is at least $q/2$ and divides the local ramification index. The local degree is therefore at least $q/2>M$, since $H\geqslant 4$. The roots in \eqref{eq:global-R.3} and all their conjugates have no finite poles, hence are integral over $\Omega[x]$. At infinity all roots of $P(x,Y)$ have relative pole order at most one, by reduction at \(y=xZ\) using the highest homogeneous part of $P$. Since \(\lvert U\rvert\leqslant M=2^d\) and \(d<h<R\), the subspace lemma now applies. We have proved

\begin{equation}\label{eq:global-R.4}
{U=\mathbb F_{2^e}x,
 \quad e=\gcd\{i-j:a_{ij}\ne0\}.}
\end{equation}

In particular \(e\mid d,h,t,K\); the last two divisibilities follow from \(t=h-d\) and the definition of \(K\).

\subsection{\texorpdfstring{Fourier inversion on \(V/U\)}{Fourier inversion on V/U}}\label{sec:s6-4}

Set \(N_0=\{z\in V^\vee:v_x(z)\geqslant -1\}\). For \(\lambda\in\mathbb F_{2^e}\) every summand of the pairing of Section~\ref{sec:s1-3} \[
 \langle z,\lambda x\rangle=
 \sum_{j=0}^{R-1}\sum_{i=0}^j
 (zP_i(x))^{2^{j-i}}(\lambda x)^{2^j}
\] has strictly positive valuation when \(z\in N_0\): each \(P_i(x)\) has order at least one. The value lies in $\mathbb F_2$, so it is zero. By \eqref{eq:global-R.4}, $N_0\subseteq U^\perp$. By \eqref{eq:global-P.11}, every coset of $W$ outside $N_0$ lies in one dual orbit. Both subspaces are stable under $\sigma$. Thus \eqref{eq:dual-inclusion}, with $N_1=N_0$, gives $W_i\subseteq N_j$ or $W_j\subseteq N_i$ for any two $G$-translates $(W_i,N_i),(W_j,N_j)$ of $(W,N_0)$.

On the finite set of translated pairs $(W_i,N_i)$ draw an arrow $i\to j$ when $W_i\not\subseteq N_j$. The arrow relation is preserved by $G$. There are no loops because \(W_i\subseteq N_i\), and no opposite edges by the preceding alternative. A shortest directed cycle would have no chords: any such arrow, together with the appropriate directed segment of the cycle, would give a shorter cycle. Index the vertices of this cycle cyclically, and choose \(z_i\in W_i\setminus N_{i+1}\). Each such set has at least $A/2$ elements. By Section~\ref{sec:s1-3}, a nonzero $G$-orbit meets any translate of $W$ in at most $A/2-1$ points. Hence the first two vectors can be chosen in distinct orbits. For any starting vertex, add the chosen vectors in cyclic order. Immediately before adding \(z_j\) (other than at the starting vertex), the preceding partial sum contains \(z_{j-1}\notin N_j\), and all its other summands belong to \(N_j\) by absence of chords and opposite edges. Hence the partial sum lies outside \(N_j\). The inclusion \(z+W_j\subseteq Gz\) outside \(N_j\), obtained by transporting the orbit condition in Section~\ref{sec:s6-2}, shows that adding \(z_j\) preserves its $G$-orbit. Thus the sum of the chosen vectors is in the $G$-orbit of the vector at every starting vertex, contradicting the distinct orbits of the first two choices. There is no directed cycle. Transitivity on the finite set of translated pairs would give positive outdegree at every vertex if any arrow existed, which is impossible. Hence all \(W_i\subseteq N_0\). Their span is \(U^\perp\), and we conclude

\begin{equation}\label{eq:global-R.6}
N_0=U^\perp.
\end{equation}

For $y\notin U=\bigcap_{\eta\in G}\eta W^\perp$, choose $\eta$ with $\eta^{-1}y\notin W^\perp$. Fourier inversion with $N_1=N_0$ gives $\eta^{-1}y+U\subseteq G(\eta^{-1}y)$ by \eqref{eq:global-R.6}. Since $U$ is $G$-invariant, this yields $y+U\subseteq Gy$. By \eqref{eq:global-R.4}, $U$ is also invariant under coefficient Frobenius. If $\gamma\in G\sigma$ fixed a nonzero class $y+U$, then $\gamma y\in Gy$, contrary to \eqref{eq:global-1} since $0,x\in U$. Thus there is no nonzero Frobenius-stable orbit on $V/U$ or, by equality of fixed-space dimensions and the fixed-point average, on its dual $U^\perp$.

Under $Z=Z'/x$, an ordered term of $P$ with exponents $(p,w)$ contributes to $Q$ a term with $x$-exponent $2^R(p-1)/w$. Thus exactly the terms with $p=1$ survive at zero, giving $(D^\dagger(Z'))^{2^R}$ of degree $2^{R-g}$, with $D^\dagger$ as in Section~\ref{sec:s1-3}. The integral roots in $Z'$ correspond to $N_0$, so the root count in Section~\ref{sec:s1-2} gives $\dim N_0=R-g$. By \eqref{eq:global-R.4}, \eqref{eq:global-R.6},

\begin{equation}\label{eq:global-R.7}
g=e.
\end{equation}

A pair of roots \(z,z+w\) in distinct orbits as in Section~\ref{sec:s6-2} supplies a nonzero residue of \(xz\) in \(\ker D^\dagger\). This kernel has size \(2^{d-g}\), so \(d-g\geqslant 1\).

\subsection{\texorpdfstring{Inertia orbits on \(V/U\)}{Inertia orbits on V/U}}\label{sec:s6-5}

At zero the reduction map on \(V_0\) has image \(\ker D\) and kernel of size \(2^g\), by the reduction of \(P(x,Y)/x\). Equations~\eqref{eq:global-R.4} and \eqref{eq:global-R.7} identify this kernel with \(U\). Put \(E_0=V/U\), \(T_0=V_0/U\), \(H_0=H_1/U\), and \(n=d-g\geqslant1\). These subspaces are stable under the Frobenius lift at zero, \(\dim T_0=n\), \(\dim(H_0/T_0)=2t\), and \(\bigcap_{\eta\in G}\eta H_0=0\) by the definition of \(U\). Inertia fixes \(T_0\) via the residue map. On \(H_0/T_0\) its action is the cyclic irreducible action of order \(b+1\) established in Section~\ref{sec:s6-3}; on $E_0/H_0$ it is trivial: reduction of $x^{1/q}y$ embeds $V/H_1$ into $\Omega$, and local automorphisms fix both $\Omega$ and the unique $q$-th root $x^{1/q}$.

The inertia orbit lengths in \(H_1\setminus V_0\) and \(V\setminus H_1\) are divisible by \(M(b+1)\) and \(q\), respectively, by the valuation denominators. The projection of an orbit to \(E_0\) has equal-sized fibers; the fiber over \(v+U\) is the orbit of \(v\) under the stabilizer of that coset. Since \(U=\mathbb F_{2^g}x\) is fixed pointwise by \(G\), the map \(\gamma\mapsto\gamma v-v\) from this stabilizer to \(U\) is a group homomorphism, and the fiber size is the order of its image, dividing \(2^g\). The projected lengths are therefore divisible by \((b+1)2^n\) and \(b2^n\), respectively. Apply the following lemma to \(E_0\) with the induced $G,I,\sigma$ actions.

\begin{lemma}\label{lem:inertia-orbits} Let \(E\) be a finite-dimensional vector space over \(\mathbb F_2\), \(G\leq\operatorname{GL}(E)\), and let \(\sigma\) normalize \(G\). Suppose that the subspaces \(0\ne T_0\subset H_0\subset E\) are \(\sigma\)-stable and that
\[
 \dim T_0=n\geqslant1,\qquad \dim(H_0/T_0)=2t,\quad t\geqslant1,\qquad \bigcap_{\eta\in G}\eta H_0=0.
\]
Let \(I\leq G\) preserve these subspaces, fix \(T_0\) pointwise and act trivially on \(E/H_0\). Suppose its image on \(H_0/T_0\) is a cyclic irreducible group of order \(b+1\), where \(b=2^t\), acting freely on nonzero vectors. If the lengths of its orbits in \(H_0\setminus T_0\) are divisible by \((b+1)2^n\) and those in \(E\setminus H_0\) by \(b2^n\), then all nonzero vectors of \(T_0\) belong to a single \(G\)-orbit, which is \(\sigma\)-stable.
\end{lemma}

\begin{proof} First we show that for every \(I\)-orbit \(O\) outside \(T_0\) and every $\mathbb F_2$-valued polynomial function $F$ of degree less than $n$ (total degree of the unique \emph{multilinear representative}, with degree at most one in each $\mathbb F_2$-coordinate),
\begin{equation}\label{eq:global-T.2}
 \sum_{v\in O}F(v)=0\quad\text{in }\mathbb F_2.
\end{equation}
For an orbit in \(H_0\setminus T_0\), its projection to \(H_0/T_0\) has size \(b+1\); divisibility and the fiber bound \(2^n\) force each fiber to be a full coset of \(T_0\). The sum of a polynomial of degree less than \(n\) over such an affine \(n\)-space vanishes, because each monomial omits at least one coordinate.

An orbit outside \(H_0\) lies in a coset of \(H_0\). With an origin and a linear splitting, write points in the coset as \((m,u)\in M_0\oplus T_0\), where \(M_0=H_0/T_0\). Each \(\gamma\in I\) acts by
\begin{equation}\label{eq:global-T.3}
 (m,u)\longmapsto(L_\gamma m+b_\gamma,\ u+D_\gamma m+e_\gamma),
\end{equation}
where \(L_\gamma\) belongs to the cyclic group and \(D_\gamma\) is linear. In the induced affine action on \(M_0\), the translations arising from elements with $L_\gamma=\mathrm{id}$ form a subspace invariant under the cyclic group, since conjugation sends a translation vector \(a\) to \(L_\gamma a\). By irreducibility this subspace is zero or all of \(M_0\). In the first case the induced affine group injects into the cyclic group of odd order $b+1$, so the projected orbit has odd size. Its equal-sized fibers, of size at most $2^n$, cannot give an orbit of size divisible by $b2^n$. Thus the projected orbit is all of $M_0$.

By \eqref{eq:global-T.3}, the stabilizer of a projected point acts on its fiber by translations in $T_0$; their image is a subspace. Since every member of $I$ fixes differences in $T_0$, transport between fibers preserves this subspace. The fibers are therefore cosets of a single subspace $T_1\subseteq T_0$, of dimension $s$, with
\[
 \lvert O\rvert=2^{2t+s},\qquad s+t\geqslant n.
\]
Let $f:M_0\to T_0/T_1$ record the coset of $T_1$ in each fiber. For every $a\in M_0$, choose $\gamma\in I$ with $L_\gamma=\mathrm{id}$ inducing translation by $a$. By \eqref{eq:global-T.3}, $f(m+a)+f(m)$ is the image of $D_\gamma m+e_\gamma$ in $T_0/T_1$, hence affine. Each coordinate of $f$ has degree at most two, since taking a first difference in a coordinate direction removes that variable from each monomial containing it, without cancellation. Choose coordinates on $T_0$ adapted to $T_1$ and lift $f$ in a complementary subspace. First restrict $F$ to the affine coset, which cannot increase its degree. Summing its multilinear representative over the $s$ fiber coordinates retains only monomials containing all those coordinates. If $s\geqslant n$, none survive. Otherwise their remaining degree is at most $n-1-s$ before substituting the quadratic coordinates of $f(m)$. After substitution it is at most $2(n-1-s)<2t$. Summing over $M_0$ therefore gives zero, since every remaining monomial omits a coordinate. This proves \eqref{eq:global-T.2}.

For a nonzero \(G\)-orbit \(C\), put \(B_C=C\cap T_0\). Equation~\eqref{eq:global-T.2} implies that the sums of every polynomial of degree less than \(n\) over \(C\) and \(B_C\) agree. For every $\eta\in G$ the same is true with $C\cap\eta T_0$ in place of $B_C$: apply the equality to $F\circ\eta$. Substituting linear forms and using $u^2=u$ as an identity of functions for each coordinate variable $u$ cannot increase its degree, so it is still less than $n$. Hence a nonempty product of at most \(n-1\) linear forms has sum zero over \(C\) if one factor vanishes on some \(\eta T_0\). The annihilators of these translates span \(E^\vee\), since the annihilator of their sum is \(\bigcap_{\eta\in G}\eta T_0=0\). By linearity in the first factor, all nonempty products of at most \(n-1\) linear forms have sum zero over \(C\), and therefore over \(B_C\).

For two distinct nonzero points \(a,a'\in T_0\), the sum of their $\mathbb F_2$-valued indicator functions has degree at most \(n-1\), since their degree-\(n\) monomials cancel; it has zero constant term because it vanishes at zero. Extend the coordinate forms on \(T_0\) to \(E\). The preceding vanishing forces \(a\) and \(a'\) to have identical membership in \(B_C\). Thus \(B_C\) is empty or all of \(T_0\setminus\{0\}\), also when \(n=1\). The orbit meeting this set is \(\sigma\)-stable because \(\sigma T_0=T_0\) and \(\sigma\) normalizes \(G\). \end{proof}

The subspaces constructed above satisfy the hypotheses of Lemma~\ref{lem:inertia-orbits}. Its conclusion contradicts the absence of nonzero Frobenius-stable orbits on \(E_0\) in Section~\ref{sec:s6-4}. This excludes the case of a repeated largest gap.

\section{Classification and effective bounds}\label{sec:s7}

\subsection{Rational points and the APN condition}\label{sec:s7-1}

For $x\ne0$, the difference map $y\mapsto f(y+x)+f(y)$ is $P_f(x,y)+f(x)+f(0)$. The polar is additive in $y$, so every nonempty fiber of the difference map is a translate of the kernel of the polar, which contains $0,x$. Thus APN means exactly that there is no zero of \(P_f\) off \(xy(x+y)=0\) over the field in question. A zero polar rules out exceptionality since fields of size greater than two then fail the test. For any nonzero polar, let \(N_n(P_f)\) count the ordered zeros off the three lines over \(k_n\).

Suppose a nontrivial geometric component of degree $e$ is defined over $k$. Let $C$ be its closure in $\mathbb P^2_k$. For the coherent structure sheaf $\mathcal O_C$, write $\chi(C,\mathcal O_C)=\sum_{i\geqslant0}(-1)^i\dim_k H^i(C,\mathcal O_C)$ for its \emph{Euler characteristic}, where $H^i$ denotes sheaf cohomology (Stacks Project, Tags \href{https://stacks.math.columbia.edu/tag/0BEI}{0BEI}, \href{https://stacks.math.columbia.edu/tag/0714}{0714} and \href{https://stacks.math.columbia.edu/tag/01BV}{01BV}). The \emph{arithmetic genus} is $\pi:=1-\chi(C,\mathcal O_C)=(e-1)(e-2)/2$ (Tag \href{https://stacks.math.columbia.edu/tag/0BYA}{0BYA}, Lemma 53.9.3). Let $\nu:C^\nu\to C$ be the normalization, so $C^\nu$ is the smooth projective model over the perfect field $k$. The \emph{geometric genus} of $C$ is $g:=\dim_k H^1(C^\nu,\mathcal O_{C^\nu})$ (cf.~Stacks Project, Tags \href{https://stacks.math.columbia.edu/tag/0BY6}{0BY6} and \href{https://stacks.math.columbia.edu/tag/0BYF}{0BYF}).

Put $Q=\lvert k_n\rvert$. By the Hasse--Weil bound \cite[eq.~(1)]{AP}, $C^\nu$ has at least $Q+1-2g\sqrt Q$ points over $k_n$; Aubry and Perret's singular-curve estimate \cite[Lemma~1]{AP} gives at least $Q+1-2g\sqrt Q-(\pi-g)$ points over $k_n$ on $C$ itself. None of the three trivial lines or the line at infinity contains $C$; together they meet it in at most $4e$ points and have effective pullback divisors on $C^\nu$ (zeros of the pulled-back linear forms counted with orders of vanishing) of total degree $4e$. Each fiber of $\nu$ over $\bar k$ has at most $e$ points, by pulling back a line through its image not containing $C$. Consequently, with $T=Q+1-2g\sqrt Q-4e$,
\begin{equation}\label{eq:collision-bound}
 N_n(P_f)\geqslant \max\{T/e,\ T-(\pi-g)\}.
\end{equation}
In particular $N_n(P_f)\to\infty$ as $n\to\infty$. This proves \textup{(\ref{item:exceptional})} implies \textup{(\ref{item:geometric})}.

Take the largest $w$ for which $P_f=P^{2^w}$ with $P$ over $k$. Thus $w$ is the least $j$ in the support of the quadratic part, and $P_y=P_0(x)\ne0$ with $P_0$ as in Section~\ref{sec:s1}. Removing this common Frobenius power preserves the zero sets and their components. For the three-variable quotient of Aubry, McGuire and Rodier \cite[p.~24]{AMR}, the change of variables $u=x+z$, $v=y+z$ gives the numerator $f(x)+f(y)+f(z)+f(x+y+z)=P_f(u,v)$ by biadditivity, and the denominator becomes $uv(u+v)$. The quotient thus equals $(uv(u+v))^{2^w-1}(P(u,v)/(uv(u+v)))^{2^w}$. When $w>0$, the extra factors $u$, $v$, $u+v$ give no zeros off the three lines in the $(u,v)$-plane.

Under condition~\textup{(\ref{item:geometric})}, let $n$ avoid the multiples of the orbit lengths of all nontrivial geometric components under the coefficient Frobenius of $k$. Over $F=k_n$ the three trivial lines are then still the only geometric components defined over $F$. For $a\in F^\times$, $P(a,Y)\ne0$ (otherwise $x=a$ is a component). The integral generic roots reduce onto $\ker P(a,Y)$ at $x=a$. A coefficient Frobenius lift $\gamma$ for $F$, fixing $x-a$, fixes only $0,x$ by Section~\ref{sec:s1-1} over $F$. As $x$ reduces to $a\ne0$, the map $\gamma-1$ is injective and hence bijective on the kernel of reduction. As in Section~\ref{sec:s1-2}, every fixed residue therefore lifts to a fixed root: subtract from any lift a preimage under $\gamma-1$ of its difference with its Frobenius image. The only fixed residues are $0,a$, so $N_n(P_f)=0$. Since $1$ and all primes $n>\deg P$ avoid these multiples, $N_1(P_f)=0$ and $N_n(P_f)=0$ for all such primes, proving \textup{(\ref{item:geometric})} implies \textup{(\ref{item:exceptional})}.

For every $n$ avoiding the above orbit-length multiples, the weaker bound $N_n(P_f)\leqslant(r_n-1)(r_n-2)=r_n^2-3r_n+2$, with $r_n=\lvert\ker P_0\cap k_n\rvert$, follows from the equality $N_n(P_f)=0$ because $r_n$ is a positive power of two. The implication just proved does not require this estimate.

The following factorizations are algebraic; the geometric condition is used only to control zeros on extensions and in Section~\ref{sec:s7-4}. Here $A,B,L$ again denote additive polynomials as in Theorem~\ref{thm:classification}.

\subsection{Factoring through the common root space}\label{sec:s7-2}

The set \(C=\{\beta\in\Omega:P(x,\beta)\equiv0\}\) is a finite Frobenius-stable $\mathbb F_2$-space: it is the common kernel of the nonzero additive coefficients of $P$ viewed as a polynomial in $x$. Its monic subspace polynomial \[
 B(Z)=\prod_{\beta\in C}(Z-\beta)
\] is separable additive over \(k\), by the basis-vector construction in Section~\ref{sec:s4-1}. Write an additive coefficient $F$ vanishing on $C$ as $F=H\circ B+R$ by division in Section~\ref{sec:s1-3}. The remainder $R$ vanishes on $C$ and has degree less than $\lvert C\rvert$, so is zero. After factoring in $y$, the resulting polynomial is still additive in $x$ and vanishes at $x\in C$: substitution of the nonconstant $B(y)$ is injective on polynomials. Thus its additive coefficients in $x$ also factor through $B$. This gives \[
 P(x,y)=P_1(B(x),B(y)).
\] The polynomial \(P_1\) is biadditive, symmetric and alternating by the same substitution argument. Its common root space is zero since $B$ is surjective over $\Omega$, and \((P_1)_y\ne0\) by the chain rule.

Under condition \textup{(\ref{item:geometric})}, any nonzero element of \(C\cap k\) would supply a nontrivial horizontal line defined over \(k\). Thus \(B\) permutes \(k\). It also permutes \(k_n\) for every sufficiently large prime \(n\), since the degrees over \(k\) of its nonzero roots are finitely many integers greater than one. On these fields the substitution is a bijection on pairs preserving the union of the three lines in both directions. Consequently $N_n(P_1)=N_n(P_f)=0$ on the same subsequence.

\subsection{Extraction of common additive left factors}\label{sec:s7-3}

Group $P_1=\sum_j A_j(H_j)$ by index differences and apply the right ideal construction of Section~\ref{sec:s1-3} to these coefficients. It gives $P_1=O(P_2)$, where $P_2=\sum_j E_j(H_j)$ has no additive left factor of degree greater than one over $\Omega$. Any additive left factor of $P_1$ over $k$ is a common left factor of the $A_j$, hence divides their right-ideal generator $O$ by composition. Thus $O$ has maximal degree. The common root space of $P_2$ is contained in that of $P_1$, hence is zero. By the chain rule $O'\ne0$ and $(P_2)_y\ne0$.

If condition \textup{(\ref{item:geometric})} holds, $N_n(P_2)\leqslant N_n(P_1)$ and Section~\ref{sec:s7-1} rules out a nontrivial geometric component of $P_2$ defined over $k$. No permutation assumption on $O$ is needed.

\subsection{Reduction to a Gold polar}\label{sec:s7-4}

Composition on the output by \(O\) preserves the maximum gap, since $E_j$ is nonzero exactly when $O\circ E_j$ is, and preserves $d$ because $O'\ne0$. If \(\deg B=2^u\), input composition adds \(u\) to both \(h\) and \(d\). For \(d\) use the chain rule and \(B'\ne0\). For $h$, each pair $i>j$ contributes ordered differences at most $i-j+u$ in the first orientation and at most $j-i+u$ in the reverse orientation. The bound $h+u$ is attained only by a pair with $i-j=h$, taking the leading term of $B$ at $i$ and the linear term at $j$. These terms have nonzero coefficients and distinct ordered indices $(i+u,j)$, so they cannot cancel. The argument includes \(u=0\).

Thus \(h-d\) is unchanged. Under condition~\textup{(\ref{item:geometric})}, $P_2$ has only the three trivial lines as geometric components defined over $k$, by the preceding subsection. Section~\ref{sec:s3} therefore gives \(T=N\) for $P_2$. If \(h>d\), then \(t\geqslant 1\). When \(t=T\), the unique pair of largest gap is \((R,t)\), excluded by Section~\ref{sec:s5}. When \(t<T\), Section~\ref{sec:s6} excludes the configuration. This proves the first assertion of Proposition~\ref{prop:gap} by contraposition; under \textup{(\ref{item:geometric})}, $h\geqslant d$ gives $h=d$. In the remaining case $h=d$, Section~\ref{sec:s4-1} forces $N=0$ because $P_2$ has no nonlinear additive left factor. Thus $R=h=d$; Section~\ref{sec:s4-2} then gives $J=0$ because its common root space is zero. Section~\ref{sec:s4-3} gives \[
 P_2(x,y)=aH_s(x,y),\qquad a\in k^\times,\quad s\geqslant 1.
\] Absorb the scalar and the initial Frobenius into \(A(Z)=O(aZ)^{2^w}\). The polar of $A(B(Z)^{2^s+1})$ is exactly $P_f$. The polynomial $A(B(Z)^{2^s+1})$ is formally quadratic: $B(Z)^{2^s+1}$ is a product of two additive polynomials, and additive output composition preserves the allowed exponents. The difference $f(Z)-A(B(Z)^{2^s+1})$ is therefore formally quadratic with zero polar, so is of the form $L(Z)+c$, since each quadratic monomial contributes its own two mixed monomials. For uniqueness, in any such representation the common root space of the polar over $\Omega$ is precisely $\ker B$: if $B(\beta)\ne0$, then $H_s(B(x),B(\beta))$ is nonconstant and cannot become zero under the nonzero additive polynomial $A$. Thus a monic separable $B$ is determined by its roots. The quadratic part has degree $(\deg A)(\deg B)(2^s+1)$: the leading term of the composition cannot be canceled by additive terms. Its odd part determines $s$. Injectivity of substitution by $B$ and $H_s$ then determines $A$. Finally $c=f(0)$ and subtraction determines $L$.

\subsection{The APN criterion on extension fields}\label{sec:s7-5}

Every function on $\mathbb F_2$ is APN. For a representation as in Corollary~\ref{cor:extensions} over $F=k_n$, where $Q:=\lvert F\rvert\geqslant4$, put $r=\lvert\ker B\cap F\rvert$. If $r>1$, the inverse image under $(B,B)$ of the three trivial lines in $B(F)^2$ consists of zeros. Subtracting the $3Q-2$ original trivial pairs gives at least $r^2(3Q/r-2)-(3Q-2)=(r-1)(3Q-2r-2)$ zeros outside them. Subtracting $3(Q-2)$ from this bound gives $(r-2)(3Q-2r-4)\geqslant0$, since $2\leqslant r\leqslant Q$ and $Q\geqslant4$. Otherwise $B$ permutes $F$, and we count zeros in the new coordinates. For \(a\ne0\) and \(y=az\), \[
 H_s(a,y)=a^{2^s+1}(z^{2^s}+z).
\] If $d=\gcd(s,mn)>1$, the zero fiber of $H_s$ contributes exactly $(Q-1)(2^d-2)$ zeros off the three lines, using $z\in\mathbb F_{2^d}\setminus\{0,1\}$. When \(\gcd(s,mn)=1\), the map \(z\mapsto z^{2^s}+z\) has two-element kernel and image of size $Q/2$. The trace $\operatorname{Tr}_{F/\mathbb F_2}(z)=\sum_{i=0}^{mn-1}z^{2^i}$ is invariant under squaring and has kernel of size $Q/2$ (the polynomial has degree $Q/2<Q$). Thus the image is the trace kernel.

In this coprime case, the fiber of $H_s$ above $t_0\ne0$ has $Q-2+S(t_0)$ points, where $S(t_0)=\sum_{v\in F}\chi(t_0v^{2^s+1})$ and $\chi(u)=(-1)^{\operatorname{Tr}_{F/\mathbb F_2}(u)}$: each nonzero $v$ with $\operatorname{Tr}_{F/\mathbb F_2}(t_0v^{2^s+1})=0$ gives two solutions with $x=v^{-1}$. Since $\gcd(2^s-1,Q-1)=1$, the gcd of $2^s+1$ and $Q-1$ equals $\gcd(2^{2s}-1,Q-1)=2^{\gcd(2s,mn)}-1$: one if $mn$ is odd and three if $mn$ is even. Thus $S(t_0)=0$ for odd $mn$. For even $mn$, $S(t)=\sum_{v\in F}\chi(tv^3)$. It is constant on the three cosets of $(F^\times)^3$ in $F^\times$, with equal values on the two noncube cosets since $S(t^2)=S(t)$. Denote the cube and noncube values by $a_0,a_1$. For $w\in F$, $\sum_{t\in F}\chi(tw)$ equals $Q$ if $w=0$ and zero otherwise: for $w\ne0$, the surjective trace takes each value equally often. This orthogonality gives $\sum_{t\in F}S(t)=Q$ and $\sum_{t\in F}S(t)^2=Q(1+3(Q-1))$, the latter by counting pairs with equal cubes. Removing $S(0)=Q$ gives $a_0+2a_1=0$ and $a_0^2+2a_1^2=6Q$. Since $a_1\equiv1\pmod3$ by the three-element fibers of cubing, $a_1=(-1)^{mn/2}\sqrt Q$ and $a_0=-2a_1$.

For bijective $B$ and $\gcd(s,mn)=1$, summing $Q-2+S(t)$ over $t\in(\ker A\cap F)\setminus\{0\}$ gives the exact number of zeros outside the three lines. For odd and even $mn$ the respective lower bounds per nonzero value are $Q-2$ and $Q-2\sqrt Q-2$, both at least $Q/2-2>0$ for $mn\geqslant3$. Conversely, if both maps permute $F$ and the gcd is one, there are no nontrivial zeros. This proves Corollary~\ref{cor:extensions}. For $Q=4$ and odd $s$, $H_s$ has six points over $1$ and none over the other nonzero values. Thus APN on $\mathbb F_4$ is equivalent to bijective $B$, odd $s$ and $A(1)\ne0$.

Under \textup{(\ref{item:geometric})}, for large primes $n$, $B$ permutes $k_n$ and $N_n(P_f)=0$. If $\gcd(s,mn)>1$ the zero fiber already contains nontrivial pairs, so $\gcd(s,mn)=1$ for all these primes. Hence $\gcd(s,m)=1$. A nonzero root of $A$ in $k$ would also belong to every $k_n$, giving nontrivial zeros by the positive lower bound for each nonzero fiber when $mn\geqslant3$. Thus $A$ permutes $k$. Hence \textup{(\ref{item:composition})} holds. Conversely, under \textup{(\ref{item:composition})}, let $h_0$ be the least common multiple of $s$ and the degrees over $k$ of the nonzero roots of $A$ and $B$. Each root degree exceeds one. Since a root of degree $j$ lies in $k_n$ exactly when $j\mid n$, the criterion for $mn\geqslant3$ depends only on $n$ modulo $h_0$ and holds for every $n$ coprime to $h_0$. This proves \textup{(\ref{item:exceptional})}. \(\square\)

\subsection{Proof of Theorem~\ref{thm:effective}}

The factorizations give $P_f=O(P_2(B(x),B(y)))^{2^w}$ and
\[
 D=2^w(\deg O)(\deg B)\deg P_2.
\]
This follows by taking highest homogeneous parts. Changing the generator $O$ only rescales $P_2$, since the units of the composition ring (invertible elements for composition) are precisely $cZ$ with $c\in k^\times$. Let $r$ be the gcd of the index differences in the support of $P_2$ and set $D_*:=\deg P_2-2^r+2$. By the line-factor argument in Section~\ref{sec:s6-3}, the only geometric line factors of $P_2$ are $x=0$ and $y=\lambda x$ for $\lambda\in\mathbb F_{2^r}$, since its common root space is zero. Hence $3\leqslant D_*\leqslant\deg P_2\leqslant D$.

Suppose $f$ is APN on $k$. Then $B$ permutes $k$, since a nonzero root in $k$ would give zeros outside the three lines. Any zero of $P_2$ off these lines would pull back under $(B,B)$ to such a zero of $P_f$, so $P_2$ has none. Hence $\gcd(r,m)=1$: a further line $y=\lambda x$ defined over $k$ would give such zeros. All other geometric components defined over $k$ have degrees $2\leqslant e\leqslant D_*-3$, so none exist if $D_*\leqslant4$. Otherwise the first bound in \eqref{eq:collision-bound}, with $g\leqslant\pi=(e-1)(e-2)/2$, excludes such a component whenever, for $u=\sqrt{\lvert k\rvert}$,
\[
 u^2-(e-1)(e-2)u+1-4e>0.
\]
The left side is nonincreasing in the integer $e\geqslant1$. Substituting $e=D_*-3$ and taking the positive root gives the finer bound with $D_*$ in place of $D$. The simpler bound implies $u>(e+1)^2$, so $u-(e-1)(e-2)>5e-1$ and the same inequality holds. Thus $P_2$ satisfies the geometric condition and Section~\ref{sec:s7-4} gives $P_2=aH_s$ with $a\in k^\times$ and $s\geqslant1$.

Restoring the factors gives the formal representation; APN on $k$ forces $\gcd(s,m)=1$ and $A$ to permute $k$ by Corollary~\ref{cor:extensions}. The converse follows from Theorem~\ref{thm:classification} and that corollary. Both thresholds are nondecreasing for integer degrees at least four: $(D-2)^4$ is increasing, and both $(D-4)(D-5)$ and $16D-52$ are nonnegative and nondecreasing there. This gives the bounds using $D$ or $\deg P_2$ as well; if $D_*=3$ there are no further components to exclude. This proves Theorem~\ref{thm:effective}. \(\square\)

\providecommand{\bysame}{\leavevmode\hbox to3em{\hrulefill}\thinspace}
\providecommand{\MR}{\relax\ifhmode\unskip\space\fi MR }
\providecommand{\MRhref}[2]{%
  \href{http://www.ams.org/mathscinet-getitem?mr=#1}{#2}
}
\providecommand{\href}[2]{#2}

\end{document}